\documentclass[twocolumn,10pt,superscriptaddress]{revtex4-2}
\usepackage[plainpages=false,pdfpagelabels,colorlinks=true,linkcolor=red,urlcolor=blue,citecolor=blue,pdftitle={Title},pdfauthor={},pdfdisplaydoctitle=true,pdfduplex=DuplexFlipLongEdge]{hyperref}
\usepackage{amsmath, amsthm, amssymb}
\usepackage{array}
\usepackage{bbold} 
\usepackage{bm}        
\usepackage[dvipsnames,usenames]{color}
\usepackage{dcolumn}
\usepackage{float}
\usepackage{graphicx}  
\usepackage{lipsum}
\usepackage{mathrsfs}
\usepackage{mathtools,amssymb,graphicx,units,bm}
\usepackage{physics}%
\usepackage{soul} 
\usepackage{booktabs}
\usepackage[normalem]{ulem}
\usepackage{subcaption}
\usepackage[toc,page]{appendix}
\usepackage{orcidlink}

\graphicspath{{figures/}}

\emergencystretch=\maxdimen
\usepackage[utf8]{inputenc}
\DeclareUnicodeCharacter{202F}{\,} 
\hypersetup{
  pdftitle={Quantum Mass Corrections and Diagnostics of the Repulsive Force
Conjecture Away from Extremality in
EMD Gravity},
  pdfauthor={S. Saoud, M. A. Rbah, R. Sammani,
  E. H. Saidi, and R. Ahl Laamara}
}
\begin{document}

\normalem

\title{\large \textbf{Quantum Mass Corrections and Diagnostics of the Repulsive Force
Conjecture Away from Extremality in
EMD Gravity}}


\author{S. Saoud\,\orcidlink{0009-0009-8165-0534}}
\email{soulaimane_saoud@um5.ac.ma}
\affiliation{LPHE-MS, Faculty of Sciences, Mohammed V University in Rabat, Rabat, Morocco}
\affiliation{Centre of Physics and Mathematics, CPM-Morocco}

\author{M. A. Rbah\,\orcidlink{0009-0007-1506-7928}}
\email{Mohamedamin_rbah@um5.ac.ma}
\affiliation{LPHE-MS, Faculty of Sciences, Mohammed V University in Rabat, Rabat, Morocco}
\affiliation{Centre of Physics and Mathematics, CPM-Morocco}

\author{R. Sammani\,\orcidlink{0009-0001-8575-4025}}
\email{rsammani@uottawa.ca}
\affiliation{LPHE-MS, Faculty of Sciences, Mohammed V University in Rabat, Rabat, Morocco}
\affiliation{Centre of Physics and Mathematics, CPM-Morocco}
\affiliation{Department of Mathematics and Statistics,
University of Ottawa, Ottawa, Ontario K1N 6N5, Canada}

\author{E. H. Saidi\,\orcidlink{0000-0003-4039-6700}}
\affiliation{LPHE-MS, Faculty of Sciences, Mohammed V University in Rabat, Rabat, Morocco}
\affiliation{Centre of Physics and Mathematics, CPM-Morocco}
\affiliation{Hassan II Academy of Science and Technology,
Kingdom of Morocco}

\author{R. Ahl Laamara\,\orcidlink{0000-0001-8410-9983}}
\affiliation{LPHE-MS, Faculty of Sciences, Mohammed V University in Rabat, Rabat, Morocco}
\affiliation{Centre of Physics and Mathematics, CPM-Morocco}
\date{\today}

\begin{abstract}
We investigate one-loop and higher-derivative corrections to electrically charged black holes in four-dimensional Einstein--Maxwell--dilaton gravity and their implications for the Weak Gravity Conjecture. Starting from the Gibbons--Maeda solution, we formulate the coupled graviton--photon--dilaton quantum problem using a unit-weight minimal field-space-covariant
background-field construction. The associated heat-kernel expansion yields a dilaton-dependent ultraviolet coefficient vector projected onto a parity-even four-derivative EMD operator basis. We keep ultraviolet running conceptually distinct from the finite Wilson coefficients governing the physical black-hole deformation. 

In the static electric sector, we reduce the corrected equations to a linear radial boundary-value problem at fixed physical charge. We determine the operator-resolved local ADM-mass response, organize the logarithmic nonlocal contribution subject to RG consistency, and identify the finite regions of Wilson-coefficient space
that move the regular solution toward, and across, the
classical EMD charge-to-mass surface. Within the reduced
space of local renormalized Wilson coefficients, we compare
the fixed-charge charge-to-mass and RFC response directions
and find them to be strongly correlated but distinct, reflecting
the additional dilaton-charge contribution to the long-range
force. The resulting effective-field-theory framework jointly
organizes the one-loop black-hole response and the
finite-distance charge-to-mass and force diagnostics.
\end{abstract}
\maketitle

\section{Introduction}
\label{sec:introduction}

The swampland program addresses which effective field theories can arise consistently from a quantum theory of gravity. It identifies low-energy consistency conditions expected to distinguish effective theories admitting an ultraviolet completion from those that cannot be embedded consistently into quantum gravity. Among these conditions, the Weak Gravity Conjecture (WGC) is one of the most widely studied because it directly relates gauge interactions, gravity, and the spectrum of charged states \cite{ArkaniHamedMotlNicolisVafa2007,HarlowHeidenreichReeceRudelius2023,FierroCota:2023bsp,Barbosa:2025smt}.

In its simplest electric formulation, the WGC requires the existence of at least one charged state whose charge-to-mass ratio is not smaller than that of the corresponding extremal black hole. This condition is closely connected with the possibility of charged black holes discharging and with the absence of an unlimited set of stable extremal remnants. Subsequent developments include tower and asymptotic versions of the conjecture, strong-field formulations, scalar extensions, and connections with long-range-force criteria \cite{HarlowHeidenreichReeceRudelius2023,HeidenreichReeceRudelius2019,Heidenreich2020,DudasGherghettaOliveVerner2024,FierroCota:2023bsp,Barbosa:2025smt,CharkaouiEtAl2024PTEP}.

Massless scalar fields generically contribute to long-range interactions and can modify the relation between superextremality and self-repulsion. This observation underlies scalar extensions of the WGC and the Repulsive Force Conjecture, for which gauge repulsion must compete with gravitational attraction and scalar-mediated forces \cite{HeidenreichReeceRudelius2019,Heidenreich2020,CremoniniJonesLiuMcPeakTang2022,DudasGherghettaOliveVerner2024}. Dilaton theories therefore allow extremality and long-range force balance to be compared within the same gravitational system.

Einstein--Maxwell--dilaton (EMD) gravity provides a simple realization of this setting. Charged static solutions were originally obtained by Gibbons and Maeda and, in the string-inspired case, by Garfinkle, Horowitz, and Strominger \cite{GibbonsMaeda1988,GarfinkleHorowitzStrominger1991}. Unlike the Reissner--Nordstr\"om geometry, the EMD solution carries a nontrivial radial scalar profile and a field-dependent gauge coupling. The dilaton therefore modifies the causal structure, the physical charge-to-mass relation, and the formal extremal limit. Recent analyses of dilatonic black holes address their perturbative dynamics, long-range scalar and electromagnetic fields, and optical properties \cite{PhysRevD.110.104036,Kan:2023gip,Promsiri:2023rez}.

Black-hole configurations provide a setting for comparing low-energy gravitational dynamics with quantum-gravity consistency conditions. Recent studies have explored asymptotic versions of the WGC in
string and M-theory compactifications, swampland-inspired constraints
on black-hole dynamics, and the optical and thermodynamic properties
of charged black holes coupled to additional matter sectors \cite{CharkaouiEtAl2024PTEP,SaoudEtAl2026PTEP,RbahEtAlBTZ2026}. These studies motivate examining how semiclassical and effective corrections modify the quantities entering black-hole consistency bounds, particularly in the presence of additional scalar degrees of freedom.

At energies below the ultraviolet completion scale, quantum-gravity effects can be organized systematically within gravitational effective field theory. The two-derivative action is supplemented by local higher-derivative interactions and by nonlocal terms associated with the propagation of massless degrees of freedom. Such corrections can modify black-hole thermodynamics, the extremality surface, and the charge-to-mass ratio, allowing the WGC to be tested in higher-derivative black-hole solutions \cite{Donoghue1994,Burgess2004,GoldbergerRothstein2006,CheungLiuRemmen2018,LogesNoumiShiu2020,AalsmaColeLogesShiu2021,Aalsma2022,CaoUeda2023,PhysRevD.110.044008,Barbosa:2025smt}.

The physical correction is generally controlled by combinations of Wilson coefficients rather than by a single higher-derivative operator. Near extremality, characteristic near-horizon scales may enhance higher-derivative effects and eventually challenge the validity of a naive derivative expansion \cite{Davies:2021frz,Criado:2024mpx,HorowitzEtAl2024}. This issue arises in the electrically charged Gibbons--Maeda family because the horizon area vanishes in the formal extremal limit whenever the dilaton coupling is nonzero. A controlled analysis should therefore approach this limit through regular non-extremal configurations without assuming that the extremal geometry admits an ordinary perturbative expansion.

Throughout this work, ``finite distance'' means a finite
separation in parameter space from the formal extremal
endpoint: all corrected responses are evaluated at fixed
$\rho=r_-/r_+<1$. It does not refer to a finite radial
extraction distance. Consequently, the condition
$z_{\rm lin}=1$ used below characterizes crossing of the
classical EMD charge-to-mass surface by a regular
nonextremal solution; it is not identified with the
higher-derivative correction to the extremality curve.

The standard off-shell effective action of a gauge theory coupled to gravity generally depends on the parametrization of the fields and on the gauge-fixing procedure. The Vilkovisky--DeWitt construction was developed to organize the effective action geometrically on the space of field configurations \cite{Vilkovisky:1984st,DeWitt:1985sg}. Together with heat-kernel and covariant perturbation methods, this framework provides a systematic route for extracting ultraviolet divergences and logarithmic effective interactions in curved spacetime \cite{Gorbar:2022xvb,Panda:2022yqu,Barvinskii:2024iqz,Ivanov:2023pgo}. Its application to the black-hole WGC has recently been considered in Einstein--Maxwell theory \cite{Antonelli:2025zwc}. Relative to Ref.~\cite{LogesNoumiShiu2020}, which derives
local four-derivative corrections to the thermodynamics and
extremal charge-to-mass ratio of four-dimensional EMD black
holes, the present work determines the ultraviolet projection
of the coupled graviton--photon--dilaton one-loop operator and
organizes the associated logarithmic nonlocal structures.
Relative to Ref.~\cite{CremoniniJonesLiuMcPeakTang2022}, which compares
higher-derivative mass and scalar-charge shifts for extremal
black holes, we construct an operator-resolved radial
boundary-value problem on regular nonextremal
Gibbons--Maeda backgrounds. The finite-distance quantities
introduced below characterize the response of these regular
solutions and are distinguished from a direct correction to
the extremality curve.

The analysis produces three principal results. First, we
construct the unit-weight minimal field-space-covariant
graviton--photon--dilaton operator and project its one-loop
logarithmic divergence onto the thirteen-element redundant
EMD projection set. This determines the dilaton-dependent
ultraviolet coefficient vector and the associated
renormalization-group running.

Second, on the explicitly specified static-electric
matching slice, we reduce the corrected equations to a
linear radial boundary-value problem at fixed physical
charge and determine the operator-resolved local ADM-mass
response of regular nonextremal Gibbons--Maeda
backgrounds. The logarithmic nonlocal mass contribution is
retained through its renormalization-group consistency
condition rather than assigned a finite value not fixed by
the present calculation.

Third, in the reduced space of local renormalized Wilson
coefficients, we compare the fixed-charge charge-to-mass
and RFC response directions. They are strongly correlated
but distinct because the RFC also depends on the
dilaton-charge response.

In Sec.~\ref{sec:classical_emd_wgc}, we review the classical Einstein--Maxwell--dilaton black-hole solution, its physical charges, and the corresponding WGC extremality condition. In Sec.~\ref{sec:quantum_effective_action}, we construct the local and nonlocal effective structures, formulate a unit-weight minimal field-space-covariant fluctuation operator, and determine the one-loop ultraviolet projection. In Sec.~\ref{sec:wgc_higher_derivative}, we derive the higher-derivative radial equations at fixed physical charge and analyze the resulting finite-distance classical-bound-crossing diagnostics. In Sec.~\ref{sec:rfc_wgc}, we study the Repulsive Force Conjecture and
compare the finite-distance charge-to-mass and RFC
responses in the reduced Wilson-coefficient space. Our results and future directions are summarized in Sec.~\ref{sec:conclusions}.


\section{Classical EMD Black Holes
and the Weak Gravity Conjecture}
\label{sec:classical_emd_wgc}

We summarize the classical electrically charged black-hole solution in four-dimensional Einstein--Maxwell--dilaton (EMD) gravity and establish the extremality relation used as the reference for the effective-field-theory analysis. The solution belongs to the Gibbons--Maeda family and includes the Reissner--Nordstr\"om solution for vanishing dilaton coupling and the string-inspired dilatonic black hole for \(a=1\) \cite{GibbonsMaeda1988,GarfinkleHorowitzStrominger1991}.

\subsection{EMD theory and the charged
Gibbons--Maeda background}
\label{subsec:emd_classical_background}

We consider four-dimensional Einstein--Maxwell--Dilaton (EMD) gravity at the two-derivative level, described by the action
\begin{equation}
S_{\rm EMD}
=
\frac{1}{16\pi}
\int d^4x\,\sqrt{-g}\,
\left[
R
-2\nabla_\mu\phi\,\nabla^\mu\phi
-e^{-2a\phi}F_{\mu\nu}F^{\mu\nu}
\right]
\label{eq:emd_action}
\end{equation}
where
\begin{equation}
F_{\mu\nu}
=
\partial_\mu A_\nu-\partial_\nu A_\mu ,
\end{equation}
and \(a\) denotes the dimensionless dilaton coupling. We introduce the field-dependent gauge kinetic function
\begin{equation}
Z(\phi)\equiv e^{-2a\phi}.
\label{eq:dilaton_gauge_coupling}
\end{equation}

The variation of Eq.~\eqref{eq:emd_action} with respect to the metric, gauge field, and dilaton yields respectively,
\begin{equation}
\begin{aligned}
G_{\mu\nu}
={}&
2\nabla_\mu\phi\,\nabla_\nu\phi
-g_{\mu\nu}(\nabla\phi)^2
\\
&+
2Z(\phi)
\left(
F_{\mu\rho}F_{\nu}{}^{\rho}
-\frac14 g_{\mu\nu}F_{\rho\sigma}F^{\rho\sigma}
\right),
\end{aligned}
\label{eq:emd_einstein_equation}
\end{equation}
\begin{equation}
\nabla_\mu\left[Z(\phi)F^{\mu\nu}\right]=0,
\label{eq:emd_maxwell_equation}
\end{equation}
and
\begin{equation}
\Box\phi
+
\frac{a}{2}
Z(\phi)F_{\mu\nu}F^{\mu\nu}
=0.
\label{eq:emd_dilaton_equation}
\end{equation}

Since the Maxwell stress tensor is traceless in four dimensions, the trace of Eq.~\eqref{eq:emd_einstein_equation} gives
\begin{equation}
R=2(\nabla\phi)^2.
\label{eq:ricci_scalar_dilaton}
\end{equation}
This relation distinguishes the EMD background from the electrovacuum Reissner--Nordstr\"om geometry. A nontrivial dilaton profile generically implies \(R\neq0\), so curvature-dependent operators involving the Ricci scalar need not vanish when evaluated on the EMD background.

We specialize to the static, spherically symmetric, purely electric sector. The metric is
\begin{equation}
ds^2
=
-\Delta(r)\,dt^2
+
\Delta^{-1}(r)\,dr^2
+
\lambda^2(r)\,d\Omega_2^2 .
\label{eq:emd_metric}
\end{equation}
The function \(\lambda(r)\) determines the geometrical radius of the two-spheres of symmetry,
\begin{equation}
A(r)=4\pi\lambda^2(r),
\end{equation}
so that, for nonvanishing dilaton coupling, the coordinate \(r\) is not in general the areal radius.

The exact electrically charged solution can be written in the Gibbons--Maeda form \cite{GibbonsMaeda1988,GarfinkleHorowitzStrominger1991,
PhysRevD.110.104036,https://doi.org/10.1155/2024/6666609},
\begin{equation}
\Delta(r)
=
\left(
1-\frac{r_+}{r}
\right)
\left(
1-\frac{r_-}{r}
\right)^{\frac{1-a^2}{1+a^2}},
\label{eq:emd_Delta}
\end{equation}
with
\begin{equation}
\lambda^2(r)
=
r^2
\left(
1-\frac{r_-}{r}
\right)^{\frac{2a^2}{1+a^2}},
\label{eq:emd_lambda}
\end{equation}
and dilaton profile
\begin{equation}
\phi(r)
=
\frac{a}{1+a^2}
\ln\left(
1-\frac{r_-}{r}
\right),
\qquad
\phi_\infty=0.
\label{eq:emd_dilaton_profile}
\end{equation}

The parameters \(r_+\) and \(r_-\) characterize the outer-horizon and charge--dilaton structure of the solution. Their relation to the ADM mass and the physical electric charge is given in the following subsection.

For the purely electric configuration, the Maxwell equation implies conservation of the dilaton-weighted electric flux. The physical charge may therefore be defined by
\begin{equation}
Q
=
\frac{1}{4\pi}
\int_{S^2_\infty}
Z(\phi)\,\star F .
\label{eq:emd_charge_definition}
\end{equation}
The metric and scalar profiles satisfy
\begin{equation}
\lambda^2(r)Z\bigl(\phi(r)\bigr)
=
\lambda^2(r)e^{-2a\phi(r)}
=
r^2,
\label{eq:emd_lambda_identity}
\end{equation}
so that the electric field reduces to the Coulomb form
\begin{equation}
F_{tr}
=
\frac{Q}{r^2},
\label{eq:emd_electric_field}
\end{equation}
up to the overall sign convention adopted for the electric potential.

For the non-extremal branch \(r_+>r_-\), the zero of \(\Delta(r)\) at \(r=r_+\) defines the outer event horizon. The interpretation of the second distinguished radius differs from that in the Reissner--Nordstr\"om solution. For \(a\neq0\), the surface \(r=r_-\) is generically associated with the singular interior structure of the dilatonic geometry rather than with a regular inner Cauchy horizon \cite{GibbonsMaeda1988,GarfinkleHorowitzStrominger1991,
Kan:2023gip,Promsiri:2023rez}.
In the limit \(a\to0\), the dilaton profile becomes trivial and the usual Reissner--Nordstr\"om causal structure is recovered.

Eqs.~\eqref{eq:emd_Delta} and \eqref{eq:emd_lambda} imply the identity
\begin{equation}
\lambda^2(r)\Delta(r)
=
(r-r_+)(r-r_-).
\label{eq:emd_Delta_lambda_identity}
\end{equation}
We use this relation below to express the physical charges in terms of \(r_\pm\) and to organize the near-horizon analysis.

\subsection{Physical parameters, classical extremality, and the Weak Gravity Conjecture}
\label{subsec:emd_extremality_wgc}
\label{subsec:emd_physical_parameters}
\label{subsec:emd_wgc}

The ADM mass is determined by the large-$r$ expansion of the metric. For the electrically charged Gibbons--Maeda solution, this expansion yields
\begin{equation}
2M
=
r_+
+
\frac{1-a^2}{1+a^2}r_-,
\label{eq:emd_mass_relation}
\end{equation}
while the physical electric charge satisfies
\begin{equation}
Q^2
=
\frac{r_+r_-}{1+a^2}.
\label{eq:emd_charge_relation}
\end{equation}
These relations determine the physical parameters of the classical solution in terms of $r_+$, $r_-$, and the dilaton coupling $a$. They reduce to the standard Reissner--Nordstr\"om relations when $a=0$.

The formal extremal configuration is approached by taking
\begin{equation}
r_+=r_-\equiv r_{\rm e}.
\label{eq:emd_extremal_limit}
\end{equation}
In this limit,
\begin{equation}
M_{\rm ext}
=
\frac{r_{\rm e}}{1+a^2},
\qquad
|Q_{\rm ext}|
=
\frac{r_{\rm e}}{\sqrt{1+a^2}},
\label{eq:emd_extremal_parameters}
\end{equation}
which gives the classical EMD extremality relation
\begin{equation}
\left(
\frac{|Q|}{M}
\right)_{\rm ext}^{\rm EMD}
=
\sqrt{1+a^2}
\label{eq:emd_extremality_bound}
\end{equation}
The corresponding classical black-hole domain is
\begin{equation}
\frac{|Q|}{M}
\leq
\sqrt{1+a^2}.
\label{eq:emd_black_hole_bound}
\end{equation}
For $a=0$, the Reissner--Nordstr\"om extremality condition $|Q|=M$ is recovered, whereas the string-inspired value $a=1$ gives
\begin{equation}
\left(
\frac{|Q|}{M}
\right)_{\rm ext}
=
\sqrt{2}.
\end{equation}

The horizon area of the purely electric dilatonic solution,
\begin{equation}
A_H
=
4\pi r_+^2
\left(
1-\frac{r_-}{r_+}
\right)^{\frac{2a^2}{1+a^2}},
\label{eq:emd_horizon_area}
\end{equation}
vanishes in the formal extremal limit whenever $a\neq0$. The extremal electric EMD configuration therefore differs qualitatively from the regular extremal Reissner--Nordstr\"om geometry. Throughout this work, Eq.~\eqref{eq:emd_extremality_bound} is accordingly understood as the limiting charge-to-mass relation approached from the regular non-extremal Gibbons--Maeda family. This distinction is relevant when considering higher-derivative and quantum corrections near extremality.

The classical extremality relation provides the reference point for formulating the Weak Gravity Conjecture in the dilatonic background. In its electric form, the WGC requires the existence of a charged state whose charge-to-mass ratio is at least as large as that of the corresponding extremal black hole \cite{ArkaniHamedMotlNicolisVafa2007,
HarlowHeidenreichReeceRudelius2023,
Tu:2024huh,Barbosa:2025smt}.
For the EMD theory considered here, this condition becomes
\begin{equation}
\frac{|q|}{m}
\geq
\sqrt{1+a^2}
\label{eq:emd_wgc_bound}
\end{equation}
Thus, unlike in the Reissner--Nordstr\"om case, the
charge-to-mass ratio associated with the classical EMD
extremality bound depends explicitly on the dilaton
coupling.

We introduce the normalized charge-to-mass parameter
\begin{equation}
z_{\rm EMD}
=
\frac{|Q|}
{\sqrt{1+a^2}\,M},
\label{eq:emd_normalized_ratio}
\end{equation}
for which the classical extremal surface is
\begin{equation}
z_{\rm EMD}^{\rm ext}=1.
\label{eq:emd_normalized_extremality}
\end{equation}
The corresponding regimes are
\begin{equation}
\begin{aligned}
z_{\rm EMD}<1
&\quad\Longleftrightarrow\quad
\text{subextremal},
\\[1mm]
z_{\rm EMD}>1
&\quad\Longleftrightarrow\quad
\text{superextremal}.
\end{aligned}
\label{eq:emd_z_interpretation}
\end{equation}
This normalization makes the direction of the higher-derivative correction explicit.

The effective theory determines the perturbative shift of this quantity,
\begin{equation}
z_{\rm EMD}
=
z_{\rm EMD}^{(0)}
+
\Delta z,
\label{eq:emd_z_shift}
\end{equation}
where $\Delta z$ receives contributions from the renormalized local higher-derivative operators and, more generally, from quantum effective interactions. At fixed physical electric charge, a positive shift in $z_{\rm EMD}$ moves the configuration toward the superextremal side of the classical EMD bound and therefore provides the black-hole diagnostic for the WGC \cite{FierroCota:2023bsp,PhysRevD.110.044008,Antonelli:2025zwc}.

\section{Quantum effective action and one-loop structure in
EMD gravity}
\label{sec:quantum_effective_action}

The leading corrections to the charged black-hole background require a
quantum effective description of the EMD system; we retain the local
higher-derivative sector and the nonlocal structures induced by massless
propagation. The coupled graviton--photon--dilaton fluctuation operator
determines the one-loop ultraviolet coefficients.

\subsection{Local and nonlocal effective structures}
\label{subsec:emd_eft_structures}

We organize the effective action at the required order as
\begin{equation}
\Gamma_{\rm EFT}
=
S_{\rm EMD}
+
\Gamma_{\rm L}
+
\Gamma_{\rm NL},
\label{eq:effective_action_decomposition}
\end{equation}
with the local higher-derivative operators collected in $\Gamma_{\rm L}$;
the contributions in $\Gamma_{\rm NL}$ arise instead from the
propagation of massless fields
\cite{BARVINSKY1990471,Gorbar:2022xvb}.
The ratio of the characteristic curvature and field-variation scales to
the ultraviolet cutoff controls the effective-field-theory expansion
\cite{Donoghue1994,Burgess2004,GoldbergerRothstein2006,
KatsMotlPadi2007,CheungLiuRemmen2018,ReallSantos2019,
CanoRuiperez2019,LogesNoumiShiu2020,CaoUeda2023,
HorowitzEtAl2024}.
When the outer-horizon radius $r_+$ sets the characteristic black-hole
length, the derivative expansion must nevertheless be assessed through
covariant local invariants; we introduce the corresponding momentum
scales as
\begin{equation}
\begin{aligned}
k_R
&\equiv
\left|
R_{\mu\nu\rho\sigma}
R^{\mu\nu\rho\sigma}
\right|^{1/4},
\\
k_\phi
&\equiv
\left|
\nabla_\mu\phi\nabla^\mu\phi
\right|^{1/2},
\\
k_F
&\equiv
\left[
Z^2
\left(
F_{\mu\nu}F^{\mu\nu}
\right)^2
\right]^{1/4}.
\end{aligned}
\label{eq:eft_characteristic_scales}
\end{equation}
These coordinate-independent scales have mass dimension one.
The definition of $k_\phi$ applies even when the asymptotic dilaton
vanishes, including the decoupling limit $a\rightarrow0$.

Local validity requires, as a necessary condition,
\begin{equation}
\epsilon_{\rm EFT}
\equiv
\sup_{r\geq r_+}
\left[
\frac{
\max\!\left\{
k_R(r),k_\phi(r),k_F(r),\ldots
\right\}
}{
\Lambda_{\rm UV}
}
\right]
\ll1,
\label{eq:eft_scale_conditions}
\end{equation}
with the ellipsis accounting for analogous covariant scales involving
additional background-field derivatives. Holding the dimensionless
charge and nonextremality parameters fixed away from singular limits
makes all these scales parametrically of order $r_+^{-1}$;
Eq.~\eqref{eq:eft_scale_conditions} then implies
\begin{equation}
r_+\Lambda_{\rm UV}\gg1,
\qquad
\rho\equiv\frac{r_-}{r_+}<1
\quad
\text{fixed away from unity}.
\label{eq:eft_validity_condition}
\end{equation}
The single-scale estimate is not uniformly valid.
Its usefulness in Eq.~\eqref{eq:eft_validity_condition} does not extend
uniformly to the near-extremal limit $\rho\rightarrow1$: additional
near-horizon scales can become parametrically enhanced, so the
invariant condition Eq.~\eqref{eq:eft_scale_conditions} requires direct
evaluation throughout the exterior region.
Perturbative control also requires the higher-derivative terms in the
equations of motion to remain smaller than the leading two-derivative
EMD terms.

The dilaton profile is nontrivial in EMD.
Imposing the leading-order classical equations gives the trace relation Eq.~\eqref{eq:ricci_scalar_dilaton} whose status is strictly on shell: it is not an off-shell operator
identity within the quantum effective action; on the classical EMD
background, it implies that the Ricci scalar generally does not vanish.
An effective description must therefore retain curvature operators
together with electromagnetic and dilaton-gradient operators.

We abbreviate the basic quantities as
\begin{equation}
Z(\phi)\equiv Z,
\qquad
F^2\equiv F_{\mu\nu}F^{\mu\nu}.
\label{eq:effective_basic_definitions}
\end{equation}
The parity-even four-derivative sector of the coupled EMD system admits
the following convenient redundant projection set:
\begin{equation}
\begin{aligned}
\mathcal O_1 & = R^2,
&
\mathcal O_2 & = R_{\mu\nu}R^{\mu\nu},
\\[1mm]
\mathcal O_3 & =
R_{\mu\nu\rho\sigma}
R^{\mu\nu\rho\sigma},
&
\mathcal O_4 & =
Z\,R\,F^2,
\\[1mm]
\mathcal O_5 & =
Z\,R_{\mu\nu}
F^{\mu\rho}F^{\nu}{}_{\rho},
&
\mathcal O_6 & =
Z\,R_{\mu\nu\rho\sigma}
F^{\mu\nu}F^{\rho\sigma},
\\[1mm]
\mathcal O_7 & =
Z^2\left(F^2\right)^2,
&
\mathcal O_8 & =
Z^2
\left(
F_{\mu\nu}\widetilde F^{\mu\nu}
\right)^2,
\\[1mm]
\mathcal O_9 & = \left(\nabla_\mu\phi\nabla^\mu\phi\right)^2,
&
\mathcal O_{10} & = R\,\nabla_\mu\phi\nabla^\mu\phi,
\\[1mm]
\mathcal O_{11} & =
R_{\mu\nu}
\nabla^\mu\phi\,\nabla^\nu\phi,
&
\mathcal O_{12} & =
Z\,\left(\nabla_\mu\phi\nabla^\mu\phi\right)\,F^2,
\\[1mm]
\mathcal O_{13} & =
Z\,
\nabla_\mu\phi\,\nabla_\nu\phi\,
F^{\mu\rho}F^{\nu}{}_{\rho}.
\end{aligned}
\label{eq:emd_four_derivative_basis}
\end{equation}
The dual field strength is defined by
\begin{equation}
\widetilde F^{\mu\nu}
=
\frac{1}{2\sqrt{-g}}
\epsilon^{\mu\nu\rho\sigma}F_{\rho\sigma}.
\end{equation}

Here $\epsilon^{\mu\nu\rho\sigma}$ denotes the totally
antisymmetric symbol normalized by
$\epsilon^{0123}=+1$, and we use the metric signature
$(-,+,+,+)$.

On the static purely electric background considered below,
\(F_{\mu\nu}\widetilde F^{\mu\nu}=0\);
the general covariant one-loop projection nevertheless retains
\(\mathcal O_8\), whose disappearance from the radial electric
equations is a background-specific simplification.
This background-specific simplification does not imply an off-shell operator identity.

Redundancy in Eq.~\eqref{eq:emd_four_derivative_basis} is intentional.
The purely gravitational operators obey the four-dimensional relation
\begin{equation}
E_4
=
\mathcal O_3
-4\mathcal O_2
+\mathcal O_1,
\label{eq:euler_density_operator_relation}
\end{equation}
with $E_4$ denoting the Euler density. A curvature decomposition also
rewrites $\mathcal O_6$ as
\begin{equation}
\mathcal O_6
=
\mathcal O_{\rm CFF}
+
2\mathcal O_5
-\frac{1}{3}\mathcal O_4,
\qquad
\mathcal O_{\rm CFF}
\equiv
Z\,C_{\mu\nu\rho\sigma}
F^{\mu\nu}F^{\rho\sigma},
\label{eq:weyl_maxwell_decomposition}
\end{equation}
where the Weyl tensor is denoted by $C_{\mu\nu\rho\sigma}$;
the interaction represented by $\mathcal O_{\rm CFF}$ remains
independent and cannot be eliminated through this decomposition of the
curvature--Maxwell operator.

Once the leading-order EMD equations are imposed, further relations
hold; examples are
\begin{equation}
\begin{aligned}
\mathcal O_1
&\doteq 4\mathcal O_9,
\qquad
\mathcal O_4
\doteq 2\mathcal O_{12},
\\[1mm]
\mathcal O_{10}
&\doteq 2\mathcal O_9,
\\[1mm]
\mathcal O_{11}
&\doteq
2\mathcal O_9
+2\mathcal O_{13}
-\frac{1}{2}\mathcal O_{12}.
\end{aligned}
\label{eq:emd_operator_eom_relations}
\end{equation}
Equality modulo the leading equations of motion and perturbative field
redefinitions is denoted by $\doteq$; these relations characterize
equivalence classes for on-shell observables, rather than off-shell
identities used in the heat-kernel calculation.
We do not impose them off shell.

For the local sector, we accordingly write
\begin{equation}
\Gamma_{\rm L}
=
\int d^4x\,\sqrt{-g}\,
\sum_{i=1}^{13}
c_i(\mu)\mathcal O_i ,
\label{eq:general_local_action}
\end{equation}
with renormalized Wilson coefficients \(c_i(\mu)\).
Finite parts require ultraviolet matching information.
The low-energy theory alone does not determine them; taking the
coefficients $c_i(\mu)$ to be independent of the dilaton assumes that
ultraviolet matching preserves the classical dilaton-shift and
gauge-field-rescaling symmetry
\begin{equation}
\phi\longrightarrow\phi+\sigma,
\qquad
A_\mu\longrightarrow e^{a\sigma}A_\mu,
\label{eq:emd_shift_rescaling_symmetry}
\end{equation}
which leaves $Z(\phi)F^2$ invariant. Without this symmetry in the
ultraviolet completion, Eq.~\eqref{eq:general_local_action} generally
requires coefficient functions $c_i(\phi,\mu)$.

A redundant projection set is intended here.
Neither a strictly complete off-shell basis nor a minimal on-shell
basis is claimed for Eq.~\eqref{eq:emd_four_derivative_basis};
integrations by parts and Bianchi identities relate its
representatives, as do the four-dimensional Euler density, terms
proportional to the leading equations of motion, and perturbative field
redefinitions within the same on-shell effective theory
\cite{LogesNoumiShiu2020,Davies:2021frz,Criado:2024mpx}.

For one-loop bookkeeping, we retain the thirteen structures after
separating total derivatives, Bianchi-reducible terms, and contributions
proportional to the leading EMD equations of motion
\cite{Barvinsky:1985an,BARVINSKY1990471,Gorbar:2022xvb}.
Projection conventions affect the individual coefficients $c_i$;
physical on-shell observables must depend only on combinations
invariant under field redefinitions.
A vanishing logarithmic coefficient does not fix finite matching:
$b_6=0$ would not imply $c_6(\mu)=0$, since the independent
Weyl--Maxwell interaction in
Eq.~\eqref{eq:weyl_maxwell_decomposition} retains a finite coefficient
set by ultraviolet matching.
That finite coefficient remains ultraviolet matching data.

Massless loops generate nonanalytic effective-action terms.
At quadratic order in generalized curvatures, the
renormalization-group-controlled nonanalytic contributions are
logarithmic; within the covariant-curvature approximation used here,
their complete set associated with the thirteen local projection
channels admits the representation
\begin{widetext}
\begin{equation}
\begin{aligned}
\Gamma_{\rm NL}
=
\int d^4x\,\sqrt{-g}\,
\Bigg[
& b_1\,
R\,
\ln\!\left(\frac{-\Box}{\mu^2}\right)
R+b_2\,
R_{\mu\nu}\,
\ln\!\left(\frac{-\Box}{\mu^2}\right)
R^{\mu\nu}+b_3\,
R_{\mu\nu\rho\sigma}\,
\ln\!\left(\frac{-\Box}{\mu^2}\right)R^{\mu\nu\rho\sigma}
\\
&+b_4\,
R\,
\ln\!\left(\frac{-\Box}{\mu^2}\right)
\left(
Z F_{\mu\nu}F^{\mu\nu}
\right)+b_5\,
R_{\mu\nu}\,
\ln\!\left(\frac{-\Box}{\mu^2}\right)
\left(
Z F^{\mu\rho}F^{\nu}{}_{\rho}
\right)
\\
&+b_6\,
R_{\mu\nu\rho\sigma}\,
\ln\!\left(\frac{-\Box}{\mu^2}\right)
\left(
Z F^{\mu\nu}F^{\rho\sigma}
\right)+b_7\,
\left(
Z F_{\mu\nu}F^{\mu\nu}
\right)
\ln\!\left(\frac{-\Box}{\mu^2}\right)
\left(
Z F_{\rho\sigma}F^{\rho\sigma}
\right)
\\
&+b_8\,
\left(
Z F_{\mu\nu}\widetilde F^{\mu\nu}
\right)
\ln\!\left(\frac{-\Box}{\mu^2}\right)
\left(
Z F_{\rho\sigma}\widetilde F^{\rho\sigma}
\right)+b_9\,
\left(
\nabla_\mu\phi\nabla^\mu\phi
\right)
\ln\!\left(\frac{-\Box}{\mu^2}\right)
\left(
\nabla_\nu\phi\nabla^\nu\phi
\right)\\
&+b_{10}\,
R\,
\ln\!\left(\frac{-\Box}{\mu^2}\right)
\left(
\nabla_\mu\phi\nabla^\mu\phi
\right)+b_{11}\,
R_{\mu\nu}\,
\ln\!\left(\frac{-\Box}{\mu^2}\right)
\left(
\nabla^\mu\phi\nabla^\nu\phi
\right)\\
&+b_{12}\,
\left(
\nabla_\mu\phi\nabla^\mu\phi
\right)
\ln\!\left(\frac{-\Box}{\mu^2}\right)
\left(
Z F_{\rho\sigma}F^{\rho\sigma}
\right)+b_{13}\,
\nabla_\mu\phi\nabla_\nu\phi\,
\ln\!\left(\frac{-\Box}{\mu^2}\right)
\left(
Z F^{\mu\rho}F^{\nu}{}_{\rho}
\right)
\Bigg].
\end{aligned}
\label{eq:complete_nonlocal_action}
\end{equation}
\end{widetext}
The renormalization scale is denoted by $\mu$.
The logarithmic operators in
Eq.~\eqref{eq:complete_nonlocal_action} act as covariant nonlocal form
factors in their respective tensor sectors; for rank-two and rank-four
structures, the notation
$\ln(-\Box/\mu^2)$ denotes the corresponding covariant tensor form
factor, rather than a scalar d'Alembertian applied separately to each
component.

We arrange Eq.~\eqref{eq:complete_nonlocal_action} to display its
correspondence with the thirteen local projection structures
$\mathcal O_1,\ldots,\mathcal O_{13}$.
The representation is not unique.
Integrations by parts, Bianchi identities, tensor identities, and
operator-basis changes can relate equivalent covariant forms;
$\Gamma_{\rm NL}$ is therefore a convenient completion of the adopted
four-derivative local basis, rather than a unique minimal form of the
full nonlocal effective action.

One low-energy quantum effective action contains these complementary
local and nonlocal contributions; its renormalized Wilson coefficients
$c_i(\mu)$ absorb ultraviolet divergences and retain finite matching
information, whereas $b_i$ multiply logarithmic nonanalytic structures
from massless propagation.
Physical observables remain independent of the renormalization scale.
The scale dependence of these contributions combines to remove
dependence on the arbitrary scale $\mu$
\cite{Donoghue:2015nba,Barvinsky:1985an,BARVINSKY1990471}.

\subsection{Field-space-covariant operator and one-loop heat-kernel structure}
\label{subsec:emd_vd_heat_kernel}

A field-space-covariant background-field construction
with the unit-weight minimal gauge choice used here supplies the coupled EMD one-loop
ultraviolet calculation; its quadratic operator follows from the
covariant Hessian and is evaluated in the unit-weight minimal
representative $\xi_G=\xi_A=1$.
The reported coefficients refer to this representative.
No explicit test of gauge-parameter independence at arbitrary finite
$\xi_G$ and $\xi_A$ is undertaken here
\cite{Vilkovisky:1984st,DeWitt:1985sg,Finn:2020nvn,
Rebhan:1986wp,Huggins:1987zw}.

The background split of the metric, gauge field, and dilaton reads
\begin{equation}
g_{\mu\nu}
=
\bar g_{\mu\nu}+h_{\mu\nu},
\qquad
A_\mu
=
\bar A_\mu+\mathfrak a_\mu,
\qquad
\phi
=
\bar\phi+\varphi ,
\label{eq:vd_background_split}
\end{equation}
and the associated fluctuation multiplet is
\begin{equation}
\eta^I
=
\begin{pmatrix}
h_{\mu\nu}\\[1mm]
\mathfrak a_\mu\\[1mm]
\varphi
\end{pmatrix},
\label{eq:vd_fluctuation_multiplet}
\end{equation}
with $10+4+1=15$ bosonic components in total.

We write the field-space covariant Hessian as
\begin{equation}
\nabla_I\nabla_J S_{\rm EMD}
=
S_{{\rm EMD},IJ}
-
\Gamma^{K}{}_{IJ}
S_{{\rm EMD},K},
\label{eq:vd_covariant_hessian}
\end{equation}
using the Levi--Civita connection $\Gamma^{K}{}_{IJ}$ of the
field-space metric
\cite{Vilkovisky:1984st,DeWitt:1985sg,Rebhan:1986wp,Huggins:1987zw}.
With the normalization of Eq.~\eqref{eq:emd_action}, we take the
relevant nonvanishing metric blocks to be
\begin{equation}
\begin{aligned}
\mathcal G_{gg}^{\mu\nu\rho\sigma}
&=
\frac14
\left(
\bar g^{\mu\rho}\bar g^{\nu\sigma}
+
\bar g^{\mu\sigma}\bar g^{\nu\rho}
-
\bar g^{\mu\nu}\bar g^{\rho\sigma}
\right),
\\[1mm]
\mathcal G_{AA}^{\mu\nu}
&=
4\bar Z\,\bar g^{\mu\nu},
\\[1mm]
\mathcal G_{\phi\phi}
&=
4,
\qquad
\bar Z=e^{-2a\bar\phi}.
\end{aligned}
\label{eq:vd_field_metric_blocks}
\end{equation}
Only relative tensor blocks are displayed here.
Equation~\eqref{eq:vd_field_metric_blocks} suppresses the common
ultralocal spacetime kernel, its delta function, and the overall
normalization; the displayed blocks are those relevant to constructing
the connection on field space.

For the covariant second variation, the quadratic form is
\begin{equation}
S^{(2)}
=
\frac12
\int d^4x\,\sqrt{-\bar g}\,
\eta^I
\Delta_{IJ}
\eta^J ,
\label{eq:vd_quadratic_action}
\end{equation}
with $\Delta_{IJ}$ the matrix differential operator obtained from
the local Levi--Civita field-space-covariant Hessian before gauge
fixing; its domain is the complete graviton--photon--dilaton
fluctuation multiplet.
The fluctuation sectors are coupled in EMD.
Graviton--photon mixing already arises from the background
electromagnetic field $\bar F_{\mu\nu}$ in Einstein--Maxwell theory;
the dilaton gradient $\bar\nabla_\mu\bar\phi$ and the dependence
$\bar Z=e^{-2a\bar\phi}$ introduce the additional graviton--dilaton
and photon--dilaton mixings
\cite{Antonelli:2025zwc}.

The field-space metric and the generators of
diffeomorphisms and $U(1)$ gauge transformations define
the background-covariant gauge functions used in the
unit-weight minimal construction
\cite{Antonelli:2025zwc,Panda:2022yqu}:
\begin{equation}
\chi_\mu
=
\bar\nabla^\nu h_{\mu\nu}
-
\frac12\bar\nabla_\mu h
-
4\bar Z\,\bar F_{\mu\nu}\mathfrak a^\nu
-
4\varphi\,\bar\nabla_\mu\bar\phi ,
\label{eq:vd_ldw_diff_gauge}
\end{equation}
together with
\begin{equation}
\chi_A
=
\bar\nabla_\mu\mathfrak a^\mu
-
2a\,
\mathfrak a^\mu
\bar\nabla_\mu\bar\phi .
\label{eq:vd_u1_gauge}
\end{equation}
We implement gauge fixing through the action
\begin{equation}
S_{\rm gf}
=
-\frac12
\int d^4x\,\sqrt{-\bar g}\,
\left[
\frac{\chi_\mu\chi^\mu}{\xi_G}
+
\frac{\chi_A^2}{\xi_A}
\right].
\label{eq:vd_gauge_fixing_action}
\end{equation}
The Faddeev--Popov sector contains the corresponding ghosts: a complex
vector for diffeomorphisms and a scalar for the Abelian symmetry, with
$4+1=5$ ghost components.

Choosing the unit-weight representative,
\begin{equation}
\xi_G=\xi_A=1,
\label{eq:vd_unit_gauge_weights}
\end{equation}

The unit-weight choice defines the local field-space-covariant
minimal representative employed in this work. It should not be
identified with the strict $\xi_G,\xi_A\to0$ Landau--DeWitt limit
or with the full Vilkovisky connection including its nonlocal
orbit-space contribution. Accordingly, the coefficients reported below are understood
within this specified minimal representative. In this
representative, the gauge-fixed bosonic quadratic action
takes the form
\begin{equation}
S_{\rm quad}
=
\frac12
\int d^4x\,\sqrt{-\bar g}\,
\eta^I
\left(\mathcal H_{\rm B}\right)_{IJ}
\eta^J ,
\label{eq:vd_physical_quadratic_action}
\end{equation}
where the canonically normalized matrix operator $\mathcal H_{\rm B}$
acts on the full 15-dimensional graviton--photon--dilaton bundle;
``bosonic'' labels this gauge-fixed field bundle, rather than its
propagating physical degrees of freedom.
The bundle dimension is not a physical-mode count.

Canonical normalization permits the minimal second-order form
\begin{equation}
\mathcal H_{\rm B}
=
-\mathbb I\,\bar\Box
-
2\mathbb W^\mu\bar\nabla_\mu
+
\mathbb P ,
\label{eq:vd_minimal_operator}
\end{equation}
with bundle identity $\mathbb I$.
First-derivative couplings reside in $\mathbb W_\mu$.
The zeroth-order matrix potential is $\mathbb P$; both matrices are
constructed from the background quantities
$\bar R_{\mu\nu\rho\sigma}$, $\bar F_{\mu\nu}$,
$\bar\nabla_\mu\bar\phi$, and
$\bar Z=e^{-2a\bar\phi}$, and retain the couplings among graviton,
photon, and dilaton fluctuations.

Their sector structure has the schematic block form
\begin{equation}
\mathbb W_\mu
=
\begin{pmatrix}
W_\mu^{hh}
&
W_\mu^{hA}
&
W_\mu^{h\phi}
\\
W_\mu^{Ah}
&
W_\mu^{AA}
&
W_\mu^{A\phi}
\\
W_\mu^{\phi h}
&
W_\mu^{\phi A}
&
W_\mu^{\phi\phi}
\end{pmatrix},
\mathbb P
=
\begin{pmatrix}
P^{hh}
&
P^{hA}
&
P^{h\phi}
\\
P^{Ah}
&
P^{AA}
&
P^{A\phi}
\\
P^{\phi h}
&
P^{\phi A}
&
P^{\phi\phi}
\end{pmatrix}.
\label{eq:vd_WP_block_structure}
\end{equation}
Mixing resides in the off-diagonal entries
\cite{PhysRevD.80.064040, Giacchini_2020}.
These entries couple the three fluctuation sectors; because their
explicit expressions are lengthy, we give them in
Appendix~\ref{app:vd_technical}.

Absorbing the first-derivative matrix defines the bundle-covariant
derivative
\begin{equation}
\mathcal D_\mu
=
\bar\nabla_\mu+\mathbb W_\mu ,
\label{eq:vd_bundle_derivative}
\end{equation}
and recasts the gauge-fixed bosonic operator in standard Laplace-type form,
\begin{equation}
\mathcal H_{\rm B}
=
-\mathcal D^2+\mathbb E,
\label{eq:vd_laplace_type}
\end{equation}
where the endomorphism reads
\begin{equation}
\mathbb E
=
\mathbb P
+
\bar\nabla_\mu\mathbb W^\mu
+
\mathbb W_\mu\mathbb W^\mu .
\label{eq:vd_endomorphism}
\end{equation}
The connection curvature is defined by the commutator
\begin{equation}
\boldsymbol\Omega_{\mu\nu}
=
[\mathcal D_\mu,\mathcal D_\nu].
\label{eq:vd_bundle_curvature}
\end{equation}

Only the bulk heat-kernel coefficient is retained.
We evaluate it after Euclidean continuation of the minimal operators
and work modulo covariant total derivatives; boundary heat-kernel
coefficients and the renormalization of boundary terms are outside the
present scope.

For the Laplace-type operator
$\mathcal H=-\mathcal D^2+\mathbb E$, the logarithmic divergence in
four dimensions is governed, modulo total derivatives, by the
Seeley--DeWitt coefficient
\cite{Barvinsky:1985an,AVRAMIDI1991712,VASSILEVICH2003279,DeWitt:1964mxt,Barvinskii:2024iqz,Ivanov:2023pgo},
\begin{equation}
\begin{aligned}
a_4(\mathcal H)
=
{\rm tr}\Bigg[
&
\frac{1}{360}
\left(
5\bar R^2
-2\bar R_{\mu\nu}\bar R^{\mu\nu}
+2\bar R_{\mu\nu\rho\sigma}
 \bar R^{\mu\nu\rho\sigma}
\right)\mathbb I
\\
&
-\frac16\bar R\,\mathbb E
+\frac12\mathbb E^2
+\frac{1}{12}
\boldsymbol\Omega_{\mu\nu}
\boldsymbol\Omega^{\mu\nu}
\Bigg].
\end{aligned}
\label{eq:vd_a4_general}
\end{equation}
Writing the coupled Faddeev--Popov operator as
$\mathcal M_{\rm gh}$ gives the usual determinant expression
\begin{equation}
\Gamma^{(1)}
=
\frac12 {\rm Tr}\ln\mathcal H_{\rm B}
-
{\rm Tr}\ln\mathcal M_{\rm gh}.
\label{eq:vd_one_loop_determinants}
\end{equation}
The ghost operator $\mathcal M_{\rm gh}$ acts on the combined complex
Grassmann multiplet $(c^\mu,c)$ for diffeomorphism and Abelian gauge
transformations; its canonical blocks appear in
Appendix~\ref{app:vd_technical}.

The usual functional-determinant weights combine the
gauge-fixed bosonic and Faddeev--Popov contributions as
\begin{equation}
a_4^{\rm net}
=
\frac12a_4^{\rm B}
-
a_4^{\rm gh},
\label{eq:vd_a4_net}
\end{equation}
and the corresponding bundle traces are
\begin{equation}
{\rm tr}_{\rm B}\mathbb I=15,
\qquad
{\rm tr}_{\rm gh}\mathbb I=5.
\label{eq:vd_bundle_traces}
\end{equation}
For the one-loop logarithmic divergence, this gives
\begin{equation}
\Gamma_{\rm div}^{(1)}
=
\frac{1}{(4\pi)^2\epsilon}
\int d^4x\,\sqrt{-\bar g}\,
a_4^{\rm net},
\label{eq:vd_gamma_div}
\end{equation}
The dimensional-regularization pole is denoted by $\epsilon$.

Evaluation of the coupled EMD quantities $\mathbb E$ and
$\boldsymbol\Omega_{\mu\nu}$ generates curvature, electromagnetic,
dilaton-gradient, and mixed invariants; off-diagonal
graviton--photon, graviton--dilaton, and photon--dilaton blocks
contribute to this expression.
We reduce it through integrations by parts, Maxwell and Riemann
Bianchi identities, and four-dimensional electromagnetic identities,
with terms proportional to the leading EMD equations of motion
separated explicitly.
The next subsection gives the dilaton-dependent projection
coefficients.
They constitute the main one-loop result; further technical details
and consistency checks are given in
Appendix~\ref{app:vd_technical}.

\subsection{One-loop projection and ultraviolet coefficients}
\label{subsec:emd_one_loop_projection}

We combine the gauge-fixed bosonic and Faddeev--Popov
heat-kernel contributions and reduce the covariant tensors; in the unit-weight minimal
representative, the resulting local logarithmic coefficient projects onto
the thirteen-element redundant EMD projection set as
\begin{equation}
a_4^{\rm net}
=
\sum_{i=1}^{13}
A_i(a)\,\mathcal O_i .
\label{eq:vd_a4_basis}
\end{equation}
This projection gives the ultraviolet coefficient vector
\begin{equation}
\begin{aligned}
A_1 &=
\frac{17}{36},
&
A_2 &=
-\frac{73}{72},
\\
A_3 &=
\frac{5}{9},
&
A_4 &=
\frac{2+a^2}{12},
\\
A_5 &=
\frac{8+a^2}{6},
&
A_6 &=0,
\\[1mm]
A_7 &=
-\frac{1+a^2}{6},
&
A_8 &=
-\frac{1+a^2}{3},
\\[1mm]
A_9 &=
-\frac{2}{3},
&
A_{10} &=
-\frac{1}{3},
\\[1mm]
A_{11} &=
-\frac{1}{6},
&
A_{12} &=
\frac{1}{3},
\\[1mm]
A_{13} &=
-\frac{2}{3}.
\end{aligned}
\label{eq:vd_A_coefficients}
\end{equation}

Two algebraic checks follow from the projection.
For the curvature--Maxwell structure $\mathcal O_6$, combining the
bosonic and ghost contributions and carrying out the covariant tensor
reduction cancels its coefficient:
\begin{equation}
A_6=0,
\label{eq:vd_A6_check}
\end{equation}
Second, the two quartic electromagnetic coefficients obey
the fixed relation
\begin{equation}
A_8=2A_7
=
-\frac{1+a^2}{3}.
\label{eq:vd_A78_check}
\end{equation}
Although $\mathcal O_8$ vanishes on the static purely
electric background, it remains part of the general off-shell
one-loop effective action

Dilaton dependence is absent from the purely gravitational
coefficients $A_1$, $A_2$, and $A_3$. In the present
projection convention, explicit dependence on $a^2$ occurs
in the curvature--Maxwell and quartic electromagnetic
sectors, whereas the displayed scalar and mixed
coefficients are constant. The full coefficient vector
nevertheless retains nontrivial dependence on the dilaton
coupling through $Z(\phi)=e^{-2a\phi}$ and the coupled
graviton--photon--dilaton fluctuation operator.

Ultraviolet poles and renormalization-group running of the local EFT
couplings follow from $A_i(a)$; these coefficients do not determine the
finite parts of the renormalized Wilson coefficients $c_i(\mu)$
entering the corrected black-hole solution.
Those finite parts depend on ultraviolet matching.

With the dimensional-regularization convention
\begin{equation}
d=4-2\epsilon,
\label{eq:vd_dimreg_convention}
\end{equation}
we obtain in minimal subtraction
\begin{equation}
c_i^{\rm bare}
=
\mu^{-2\epsilon}
\left[
c_i(\mu)
-
\frac{A_i(a)}
{(4\pi)^2\epsilon}
\right].
\label{eq:vd_bare_coefficients}
\end{equation}
Holding the two-derivative coupling $a$ fixed then gives
\begin{equation}
\beta_i
\equiv
\mu\frac{dc_i}{d\mu}
=
-\frac{A_i(a)}{8\pi^2}.
\label{eq:vd_beta_general}
\end{equation}

Taking $a\to0$ recovers the classical charged
Reissner--Nordstr\"om background; the quantum theory retains the
dilaton as a decoupled massless scalar, so its coefficient vector
belongs to Einstein--Maxwell theory supplemented by that scalar.
It is not the pure Einstein--Maxwell one-loop result.

The coefficients in Eq.~\eqref{eq:vd_A_coefficients} obtained in the unit-weight minimal realization of the
background-covariant gauge functions refer to Eq.~\eqref{eq:vd_unit_gauge_weights}.
Arbitrary finite $\xi_G$ and $\xi_A$ would require a fully
independent generalized nonminimal heat-kernel computation; such a
calculation is outside the present scope, and the reported ultraviolet
coefficients refer to the specified unit-weight minimal representative

\section{Local and nonlocal corrections to the EMD black
hole at fixed physical charge}
\label{sec:wgc_higher_derivative}

The electrically charged Gibbons--Maeda black hole receives perturbative
corrections from the renormalized local higher-derivative action and the
logarithmic nonlocal one-loop sector; we determine the resulting fixed-charge mass and
charge-to-mass responses on regular nonextremal
backgrounds. The local ADM
response is computed explicitly. When the dilaton coupling is nonzero, the
formal extremal electric EMD configuration is singular; regular non-extremal
solutions instead determine the finite-distance displacement of the normalized
charge-to-mass ratio relative to the classical EMD extremality bound. The
complete nonlocal contribution remains parametric and obeys RG consistency.

\subsection{Local and nonlocal radial reduction at fixed physical charge}
\label{subsec:sec4_radial_reduction}

Variations of the local and nonlocal actions define the effective EMD sources;
variation with respect to the metric, gauge potential, and dilaton gives the
stress tensor, electric current, and scalar source, respectively. The two
sectors enter each source additively:
\begin{equation}
\begin{aligned}
T_{\mu\nu}^{\rm EFT}
&\equiv
-\frac{2}{\sqrt{-g}}\,
\frac{\delta\!\left(
\Gamma_{\rm L}+\Gamma_{\rm NL}
\right)}
{\delta g^{\mu\nu}}
=
T_{\mu\nu}^{\rm L}
+
T_{\mu\nu}^{\rm NL},
\\[1mm]
J_{\rm EFT}^{\nu}
&\equiv
-\frac{1}{\sqrt{-g}}\,
\frac{\delta\!\left(
\Gamma_{\rm L}+\Gamma_{\rm NL}
\right)}
{\delta A_{\nu}}
=
J_{\rm L}^{\nu}
+
J_{\rm NL}^{\nu},
\\[1mm]
\mathcal S_{\rm EFT}
&\equiv
-\frac{1}{\sqrt{-g}}\,
\frac{\delta\!\left(
\Gamma_{\rm L}+\Gamma_{\rm NL}
\right)}
{\delta\phi}
=
\mathcal S_{\rm L}
+
\mathcal S_{\rm NL}.
\end{aligned}
\label{eq:sec4_effective_sources}
\end{equation}
The effective stress tensor, current, and scalar source modify the Einstein,
Maxwell, and dilaton equations at the same perturbative order; we write the
corrected EMD system with the preceding source conventions below. Only
first-order EFT terms are retained:
\begin{equation}
\begin{aligned}
G_{\mu\nu}
={}&
2\nabla_\mu\phi\,\nabla_\nu\phi
-g_{\mu\nu}(\nabla\phi)^2
\\
&+
2Z
\left(
F_{\mu\rho}F_{\nu}{}^{\rho}
-\frac{1}{4}g_{\mu\nu}F^2
\right)
+
8\pi T_{\mu\nu}^{\rm EFT},
\\[1mm]
\nabla_\mu\!\left(ZF^{\mu\nu}\right)
={}&
4\pi J_{\rm EFT}^{\nu},
\\[1mm]
\Box\phi
+\frac{a}{2}ZF^2
={}&
4\pi\mathcal S_{\rm EFT}.
\end{aligned}
\label{eq:sec4_corrected_eom}
\end{equation}
Both local and nonlocal sources are explicit. For
Eq.~\eqref{eq:sec4_corrected_eom}, their variational expressions are collected
in Appendix~\ref{app:local_sources}; the expressions there enter the corrected
EMD equations before the subsequent reduction to the radial boundary-value
problem is carried out.

The independent Weyl--Maxwell interaction associated with
$\mathcal O_6$ retains a finite matching coefficient
$c_6(\mu)$ and is not eliminated by the leading-order
equations of motion. In the operator-resolved radial analysis
below, we restrict to the consistent matching subspace
$c_6(\mu)=0$. Since $A_6=0$, Eq.~\eqref{eq:vd_beta_general}
gives $\beta_6=0$ at the order considered, so this restriction
is stable under the one-loop logarithmic running. The radial
action displayed below therefore defines the coefficient
subspace used for the numerical analysis, rather than the most
general static-electric EMD effective action.

Within this restricted coefficient subspace, the radial local
action is represented by
\begin{equation}
\begin{aligned}
\Gamma_{\rm L}^{\rm rad}
={}&
\int d^4x\,\sqrt{-g}\,
\Big[
\widehat c_1\mathcal O_1
+\widehat c_4\mathcal O_4
+\widehat c_7\mathcal O_7
\\
&\qquad
+\widehat c_9\mathcal O_9
+\widehat c_{12}\mathcal O_{12}
+\widehat c_{13}\mathcal O_{13}
\Big].
\end{aligned}
\label{eq:sec4_local_reduced_action}
\end{equation}
The reduction reorganizes the renormalized Wilson coefficients. Each coefficient
in the radial representative is a linear combination of the original couplings;
the following relations specify those combinations for the retained structures
and determine their weights in the reduced local action:
\begin{equation}
\begin{aligned}
\widehat c_1&=c_1,
\\
\widehat c_4&=c_4,
\\
\widehat c_7
&=
c_7+c_2+4c_3+\frac12c_5,
\\
\widehat c_9
&=
c_9+4c_2+12c_3+2c_{10}+2c_{11},
\\
\widehat c_{12}
&=
c_{12}-2c_2-8c_3-\frac12c_{11},
\\
\widehat c_{13}
&=
c_{13}+8c_2+32c_3+2c_5+2c_{11}.
\end{aligned}
\label{eq:sec4_local_combinations}
\end{equation}
The reduction is algebraic on this background. The radial electric ansatz
imposes two identities on the local invariants; the dual field-strength
contraction vanishes, and the two mixed operators below become proportional when
evaluated on the purely electric, spherically symmetric configuration:
\begin{equation}
F_{\mu\nu}\widetilde F^{\mu\nu}=0,
\qquad
\mathcal O_{13}
=
\frac12\mathcal O_{12},
\label{eq:sec4_electric_relations}
\end{equation}
A single mixed coefficient survives this reduction. The relation between the two
operators makes their couplings enter the radial deformation only through a
linear combination; we denote that combination by the effective coefficient
defined here for the purely electric calculation:
\begin{equation}
\widehat c_{12}^{\rm eff}
\equiv
\widehat c_{12}
+\frac12\widehat c_{13}
\label{eq:sec4_c12eff}
\end{equation}
For the fixed-horizon calculation, the radial action is represented by five
operator directions; we retain this partially reduced choice throughout the
local response calculation rather than imposing further on-shell relations
separately. The effective combination enters at first order:
\begin{equation}
I\in
\left\{
1,\,
4,\,
7,\,
9,\,
12^{\rm eff}
\right\}.
\label{eq:sec4_local_basis}
\end{equation}
The five-parameter representative is not on-shell minimal. Further leading-order
equation-of-motion relations from the covariant EFT analysis require
accompanying perturbative redefinitions of the solution and its boundary data;
they are therefore left unapplied in the fixed-horizon parametrization used
below.

The coefficients $\widehat c_I$ are finite renormalized couplings. Identifying
them with the one-loop ultraviolet coefficients $A_i(a)$ would conflate the
renormalized local higher-derivative sector with its ultraviolet data; the two
sets of coefficients must therefore remain distinct throughout the radial
response calculation.

We perturb the temporal and radial metric components, the dilaton, and the
electrostatic potential about the Gibbons--Maeda solution; the following ansatz
separates the undeformed fields from their first-order corrections explicitly.
Four radial functions describe the deformation:

\begin{equation}
\begin{aligned}
-g_{tt}
&=
\Delta(r)
+\varepsilon\,\delta(r),
\\
g^{rr}
&=
\Delta(r)
+\varepsilon\,\gamma(r),
\\
\phi(r)
&=
\phi_0(r)
+\varepsilon\,\psi(r),
\\
A_t(r)
&=
A_t^{(0)}(r)
+\varepsilon\,\delta A_t(r),
\end{aligned}
\label{eq:sec4_perturbations}
\end{equation}

The bookkeeping parameter $\varepsilon$ is set to unity only after
linearization; until that step, it records the perturbative order assigned to
the corrections of the metric, dilaton, and electric potential. The expansion
is truncated at first order.

The conserved electric flux---protected by gauge invariance in each effective
sector---defines the physical charge; its two-derivative Maxwell term,
renormalized local corrections, and logarithmic nonlocal contributions have the
following manifestly covariant form. The electric radial reduction is not yet
imposed:

\begin{widetext}
\begin{equation}
\begin{aligned}
Q_{\rm phys}
=
\frac{1}{8\pi}
\int_{S^2_\infty}
dS_{\mu\nu}\,
\Bigg\{
&ZF^{\mu\nu}
-16\pi\widehat c_4\,ZR\,F^{\mu\nu}
-32\pi\widehat c_7\,Z^2
\left(F_{\rho\sigma}F^{\rho\sigma}\right)F^{\mu\nu}-16\pi\widehat c_{12}\,
Z\left(\nabla_\rho\phi\nabla^\rho\phi\right)F^{\mu\nu}
\\
&-16\pi\widehat c_{13}\,
Z\nabla^{[\mu}\phi\,
\nabla_\rho\phi\,
F^{|\rho|\nu]}-16\pi b_4\,
ZF^{\mu\nu}
\ln\!\left(\frac{-\Box}{\mu^2}\right)R\\
&-32\pi b_7\,
ZF^{\mu\nu}
\ln\!\left(\frac{-\Box}{\mu^2}\right)
\left(
ZF_{\rho\sigma}F^{\rho\sigma}
\right)-16\pi b_{12}\,
ZF^{\mu\nu}
\ln\!\left(\frac{-\Box}{\mu^2}\right)
\left(
\nabla_\rho\phi\nabla^\rho\phi
\right)
\\
&-8\pi b_5\,Z
\Bigg\{
\left[
\ln\!\left(\frac{-\Box}{\mu^2}\right)
R^{\mu}{}_{\rho}
\right]
F^{\rho\nu}
-
\left[
\ln\!\left(\frac{-\Box}{\mu^2}\right)
R^{\nu}{}_{\rho}
\right]
F^{\rho\mu}
\Bigg\}
\\
&-8\pi b_{13}\,Z
\Bigg\{
\left[
\ln\!\left(\frac{-\Box}{\mu^2}\right)
\left(
\nabla^{\mu}\phi\,\nabla_{\rho}\phi
\right)
\right]
F^{\rho\nu}-
\left[
\ln\!\left(\frac{-\Box}{\mu^2}\right)
\left(
\nabla^{\nu}\phi\,\nabla_{\rho}\phi
\right)
\right]
F^{\rho\mu}
\Bigg\}
\Bigg\}.
\end{aligned}
\label{eq:sec4_Qphys_complete}
\end{equation}
\end{widetext}

The logarithmic terms in Eq.~\eqref{eq:sec4_Qphys_complete} are derived with
form factors taken to be formally self-adjoint in the covariant inner product;
this assumption is applied before the purely electric radial reduction.
Associated boundary terms are assumed to vanish. On the purely electric radial
background, the local terms proportional to $\widehat c_{12}$ and
$\widehat c_{13}$ enter the conserved charge only through the previously defined
effective coefficient $\widehat c_{12}^{\rm eff}$.

The operator $\Box=g^{\rho\sigma}\nabla_\rho\nabla_\sigma$ is the covariant
d'Alembertian. When its logarithm acts on rank-two quantities such as
$R_{\mu\nu}$ or $\nabla_\mu\phi\nabla_\nu\phi$, the relevant object is a covariant
tensor form factor; $\ln(-\Box/\mu^2)$ must then retain the connection terms
appropriate to that rank.

The leading term in Eq.~\eqref{eq:sec4_Qphys_complete} carries the two-derivative
dilaton-weighted Maxwell flux. The remaining direct flux corrections split by
sector. The coefficients $\widehat c_4$, $\widehat c_7$, $\widehat c_{12}$, and
$\widehat c_{13}$ multiply the renormalized local higher-derivative terms; the
logarithmic nonlocal terms enter with $b_4$, $b_5$, $b_7$, $b_{12}$, and $b_{13}$
and contribute directly to the conserved electric flux.

The channels $\bar b_1$, $\bar b_2$, $b_9$, $b_{10}$, and $b_{11}$ contain no
explicit electromagnetic field strength; they therefore enter the mass response
through the metric and dilaton equations rather than directly through the
conserved Maxwell flux. Their contribution to the radial solution remains. The
coefficient $b_6$ vanishes, and the electric background removes the $b_8$ channel
through Eq.~\eqref{eq:sec4_electric_relations}.

With standard asymptotically flat falloff, the higher-derivative terms in the
displacement tensor decay at spatial infinity; the boundary-value problem
nevertheless fixes the physical electric charge through the complete conserved
flux. Finite-radius terms must therefore be retained explicitly.

The total physical electric charge is fixed. The first-order charge variation
must therefore cancel between the two-derivative, local higher-derivative, and
nonlocal logarithmic sectors; the radial boundary-value problem imposes the
following constraint on the combined deformation of the electric flux:
\begin{equation}
\delta Q_{\rm phys}
=
\delta Q_{\rm EMD}
+
\delta Q_{\rm L}
+
\delta Q_{\rm NL}
=
0.
\label{eq:sec4_fixed_charge}
\end{equation}
Charge conservation fixes the electric-field perturbation. An independent
asymptotic electric mode would change the total physical charge; at fixed
charge, the corrected Maxwell constraint instead ties the electric-field
deformation to the metric and dilaton perturbations and the effective
interactions.

A single radial integration fixes the electric-field correction. We integrate
the corrected Maxwell equation once and impose Eq.~\eqref{eq:sec4_fixed_charge}
on the resulting flux; the electric potential derivative then depends on the
metric and dilaton perturbations together with the local and logarithmic
sources:
\begin{widetext}
\begin{equation}
\begin{aligned}
\delta A_t'(r)
={}&
\frac{Q}{r^2}
\left[
\frac{\gamma(r)-\delta(r)}
     {2\Delta(r)}
-2a\,\psi(r)
\right] -16\pi\widehat c_4\,
R_0(r)\frac{Q}{r^2}
+
64\pi\widehat c_7\,
Z_0(r)\frac{Q^3}{r^6} -16\pi\widehat c_{12}^{\rm eff}\,
\Delta(r)\,[\phi_0'(r)]^2
\frac{Q}{r^2}
\\
& -16\pi b_4\,
\frac{Q}{r^2}
\left[
\ln\!\left(
\frac{-\Box}{\mu^2}
\right)R
\right]_0-32\pi b_7\,
\frac{Q}{r^2}
\left[
\ln\!\left(
\frac{-\Box}{\mu^2}
\right)
\left(
ZF_{\rho\sigma}F^{\rho\sigma}
\right)
\right]_0 -16\pi b_{12}\,
\frac{Q}{r^2}
\left[
\ln\!\left(
\frac{-\Box}{\mu^2}
\right)
\left(
\nabla_\rho\phi\nabla^\rho\phi
\right)
\right]_0
\\
&-8\pi b_5\,
\frac{Q}{r^2}
\Bigg\{
\left[
\ln\!\left(
\frac{-\Box}{\mu^2}
\right)
R^{\mu}{}_{\nu}
\right]^{t}{}_{t}+
\left[
\ln\!\left(
\frac{-\Box}{\mu^2}
\right)
R^{\mu}{}_{\nu}
\right]^{r}{}_{r}
\Bigg\}_0 -8\pi b_{13}\,
\frac{Q}{r^2}
\Bigg\{
\left[
\ln\!\left(
\frac{-\Box}{\mu^2}
\right)
\left(
\nabla^{\mu}\phi\,\nabla_{\nu}\phi
\right)
\right]^{t}{}_{t}\\
&+
\left[
\ln\!\left(
\frac{-\Box}{\mu^2}
\right)
\left(
\nabla^{\mu}\phi\,\nabla_{\nu}\phi
\right)
\right]^{r}{}_{r}
\Bigg\}_0 .
\end{aligned}
\label{eq:sec4_deltaAt_complete}
\end{equation}
\end{widetext}
The background dilaton factor is \(
Z_0(r)=e^{-2a\phi_0(r)}
\). The subscript ``$0$'' specifies the
undeformed Gibbons--Maeda solution as the evaluation background; it applies to
each local invariant and to each nonlocal form factor appearing in the
fixed-charge electric-field perturbation.

The first line of Eq.~\eqref{eq:sec4_deltaAt_complete} contains the linearized
two-derivative response. The other logarithmic channels enter Einstein and
dilaton equations. Terms proportional to $\widehat c_4$, $\widehat c_7$, and
$\widehat c_{12}^{\rm eff}$ come from the reduced local action; $b_4$, $b_5$,
$b_7$, $b_{12}$, and $b_{13}$ instead multiply the nonlocal corrections that
enter directly through the fixed-charge Maxwell constraint.

The radial construction is not repeated here. Substituting
Eq.~\eqref{eq:sec4_deltaAt_complete} into the linearized Einstein and dilaton
equations gives a common first-order affine radial problem; its local and
nonlocal source vectors and near-horizon Frobenius construction are derived in
Appendices~\ref{app:local_sources} and \ref{app:radial_reduction}.

The Riemann-squared logarithmic structure can be expressed through the scalar
and rank-two curvature channels; the reduction given in
Appendix~\ref{app:local_sources} fixes the two coefficient combinations used in
the nonlocal radial action below. The reduction is at quadratic
generalized-curvature order:
\begin{equation}
\bar b_1=b_1-b_3,
\qquad
\bar b_2=b_2+4b_3.
\label{eq:sec4_bbar}
\end{equation}
All logarithmic coefficients are specified here. At $a=1/2$, their benchmark
values are listed below; these values determine the reduced curvature
combinations as well as the remaining logarithmic coefficients that enter the
scalar and rank-two sectors of the electric radial calculation:
\begin{equation}
\begin{aligned}
b_1 &=
-\frac{17}{576\pi^2},
&
b_2 &=
\frac{73}{1152\pi^2},
&
b_3 &=
-\frac{5}{144\pi^2},
\\
b_4 &=
-\frac{3}{256\pi^2},
&
b_5 &=
-\frac{11}{128\pi^2},
&
b_6 &=0,
\\
b_7 &=
\frac{5}{384\pi^2},
&
b_8 &=
\frac{5}{192\pi^2},
&
b_9 &=
\frac{1}{24\pi^2},
\\
b_{10} &=
\frac{1}{48\pi^2},
&
b_{11} &=
\frac{1}{96\pi^2},
&
b_{12} &=
-\frac{1}{48\pi^2},
\\
b_{13} &=
\frac{1}{24\pi^2}.
\end{aligned}
\label{eq:benchmark_log_coefficients}
\end{equation}
The reduced curvature coefficients follow immediately. Substitution of the
benchmark logarithmic coefficients into the preceding combinations fixes the
scalar and rank-two curvature weights; the resulting values enter the
corresponding terms of the reduced nonlocal action and radial equations:
\begin{equation}
\bar b_1
=
\frac{1}{192\pi^2},
\qquad
\bar b_2
=
-\frac{29}{384\pi^2}.
\label{eq:sec4_bbar_half}
\end{equation}
The electric ansatz fixes the active-channel count. Because $b_6=0$ and the
purely electric ansatz removes the $b_8$ channel, only ten logarithmic structures
contribute to the radial equations; this count retains the scalar and rank-two
sectors of the reduced nonlocal action.

Because the scalar channels form a single action sector,
products of scalar generalized curvatures carry the scalar
part of the reduced logarithmic action. After substituting
the curvature combinations, this sector retains the
scalar-curvature, electromagnetic, and dilaton structures
entering the radial sources:
\begin{equation}
\begin{aligned}
\Gamma_{\rm NL}^{(0)}
=
\int d^4x\sqrt{-g}\,
\Bigg[
&
\bar b_1
R
\ln\!\left(
\frac{-\Box}{\mu^2}
\right)R
\\
&
+b_4
R
\ln\!\left(
\frac{-\Box}{\mu^2}
\right)
\left(
ZF_{\rho\sigma}F^{\rho\sigma}
\right)
\\
&
+b_7
\left(
ZF_{\rho\sigma}F^{\rho\sigma}
\right)
\ln\!\left(
\frac{-\Box}{\mu^2}
\right)
\left(
ZF_{\alpha\beta}F^{\alpha\beta}
\right)
\\
&
+b_9
\left(
\nabla_\rho\phi\nabla^\rho\phi
\right)
\ln\!\left(
\frac{-\Box}{\mu^2}
\right)
\left(
\nabla_\sigma\phi\nabla^\sigma\phi
\right)
\\
&
+b_{10}
R
\ln\!\left(
\frac{-\Box}{\mu^2}
\right)
\left(
\nabla_\rho\phi\nabla^\rho\phi
\right)
\\
&
+b_{12}
\left(
\nabla_\rho\phi\nabla^\rho\phi
\right)
\ln\!\left(
\frac{-\Box}{\mu^2}
\right)
\left(
ZF_{\alpha\beta}F^{\alpha\beta}
\right)
\Bigg].
\end{aligned}
\label{eq:sec4_NL_scalar}
\end{equation}
The remaining action sector carries tensor structure. Rank-two curvature and
dilaton tensors couple through the covariant logarithmic operator in this part
of the action; the contractions below retain the tensor channels that supplement
the scalar contributions to the radial sources:
\begin{equation}
\begin{aligned}
\Gamma_{\rm NL}^{(2)}
=
\int d^4x\sqrt{-g}\,
\Bigg[
&
\bar b_2
R_{\mu\nu}
\ln\!\left(
\frac{-\Box}{\mu^2}
\right)
R^{\mu\nu}
\\
&
+b_5
R_{\mu\nu}
\ln\!\left(
\frac{-\Box}{\mu^2}
\right)
\left(
ZF^{\mu\rho}F^\nu{}_{\rho}
\right)
\\
&
+b_{11}
R_{\mu\nu}
\ln\!\left(
\frac{-\Box}{\mu^2}
\right)
\left(
\nabla^\mu\phi\nabla^\nu\phi
\right)
\\
&
+b_{13}
\nabla_\mu\phi\nabla_\nu\phi
\ln\!\left(
\frac{-\Box}{\mu^2}
\right)
\left(
ZF^{\mu\rho}F^\nu{}_{\rho}
\right)
\Bigg].
\end{aligned}
\label{eq:sec4_NL_tensor}
\end{equation}
The form factors retain their metric dependence. Variations of
Eqs.~\eqref{eq:sec4_NL_scalar} and \eqref{eq:sec4_NL_tensor} therefore include the
logarithmic operators themselves; Appendix~\ref{app:local_sources} gives the
resolvent representation, scalar and rank-two sources, and radial reduction,
with the affine system and horizon regularity conditions developed in
Appendix~\ref{app:radial_reduction}.

The mass decomposition includes all three sectors. At fixed physical charge,
the formal mass correction separates into a local term and the scalar and
rank-two logarithmic responses; the total ADM shift is their sum once the
complete radial problem is solved:
\begin{equation}
\delta M_{\rm tot}
=
\delta M_{\rm L}
+
\delta M_{\rm NL}^{(0)}
+
\delta M_{\rm NL}^{(2)},
\end{equation}
The logarithmic responses are grouped together. The scalar and rank-two terms in
the preceding ADM decomposition jointly define the complete nonlocal mass shift;
this notation keeps their combined contribution separate from the local response
without identifying their distinct radial dynamics:
\begin{equation}
\delta M_{\rm NL}
\equiv
\delta M_{\rm NL}^{(0)}
+
\delta M_{\rm NL}^{(2)}.
\end{equation}
The terms $\delta M_{\rm NL}^{(0)}$ and $\delta M_{\rm NL}^{(2)}$ label the scalar
and rank-two logarithmic responses, respectively; their sum is retained instead
as a parametric one-loop contribution whose scale dependence is constrained by
renormalization-group consistency. The operator-resolved local response is
evaluated explicitly. The scans below map how a prescribed nonlocal response
shifts the finite-distance classical-bound-crossing line; no independently extracted numerical
value is assigned to $\delta M_{\rm NL}$.
\subsection{RG-consistent finite-distance
classical-bound crossing and mass-response diagnostics}
\label{subsec:sec4_RG_WGC}
\label{subsec:sec4_RG}
\label{subsec:sec4_WGCfinal}

Renormalization-scale dependence belongs separately to the local and logarithmic
nonlocal mass contributions; their sum must be independent of that scale because
the total ADM-mass shift is a physical quantity in the present calculation. The
logarithm fixes the sign convention.
\begin{equation}
\mu\frac{d}{d\mu}
\ln\!\left(
\frac{-\Box}{\mu^2}
\right)
=
-2,
\qquad
b_i
=
-\frac{A_i}{16\pi^2}.
\label{eq:sec4_RG_log_relation}
\end{equation}
The complete one-loop response obeys RG invariance. Its scale derivative
combines the explicit dependence of the nonlocal correction with the running of
the reduced local coefficients; the residual written below tests whether these
contributions cancel in the total ADM-mass shift:
\begin{equation}
\mathcal R_{\rm RG}
\equiv
\frac{d\,\delta M_{\rm tot}}{d\ln\mu}
=
\frac{d\,\delta M_{\rm NL}}{d\ln\mu}
+
\sum_{I\in\{1,4,7,9,12^{\rm eff}\}}
\widehat\beta_I\,
\delta M_I^{\rm L}
\simeq
0.
\label{eq:sec4_RG_residual}
\end{equation}
At $a=1/2$, $r_+=2$, and $\rho=0.95$, the explicit local calculation fixes the
scale derivative of the local ADM response; its benchmark value supplies the
local term in the RG cancellation required of the complete one-loop mass shift.
Only the local derivative is evaluated here.
\begin{equation}
\frac{d}{d\ln\mu}\delta M_{\rm L}
\simeq
0.1160886.
\label{eq:local_mass_running}
\end{equation}
The physical ADM mass cannot retain the benchmark scale dependence of the local
sector; the logarithmic nonlocal response must supply an equal and opposite
contribution so that the derivative of the complete correction vanishes. Only
its scale derivative is fixed here:
\begin{equation}
\frac{d}{d\ln\mu}\delta M_{\rm NL}
\simeq
-0.1160886.
\label{eq:nonlocal_mass_running}
\end{equation}
The quoted derivative constrains the running, not the value, of
$\delta M_{\rm NL}$; it is an RG-consistency target for the nonlocal response
rather than an independently extracted numerical mass correction in the present
calculation. The consistently combined response must be scale independent:
\begin{equation}
\frac{d}{d\ln\mu}
\delta M_{\rm tot}
\simeq
0.
\end{equation}

The physical electric charge does not vary. At first order, the displacement of
the normalized EMD charge-to-mass ratio therefore depends only on the change in
the total ADM mass; the following relation expresses that shift relative to the
undeformed background value:
\begin{equation}
z_{\rm lin}(\rho,\mu)
\equiv
z_0(\rho)+\delta z(\rho,\mu)
=
z_0(\rho)
\left[
1-
\frac{\delta M_{\rm tot}(\rho,\mu)}
{M_0(\rho)}
\right].
\label{eq:zlin_definition}
\end{equation}
Eq.~\eqref{eq:zlin_definition} characterizes the
fixed-charge response of a regular nonextremal solution.
The reference value is the classical EMD charge-to-mass
surface. Accordingly, the condition
$z_{\rm lin}=1$ identifies the point at which the corrected
regular solution crosses this classical surface.

For $a\neq0$, this finite-distance crossing is not identified
with the corrected extremality condition
$z_{\rm ext}=1+\delta z_{\rm ext}$, because the formal
extremal Gibbons--Maeda endpoint is singular. We therefore
use $z_{\rm lin}=1$ as a classical-bound-crossing diagnostic
for the regular branch. Determining $\delta z_{\rm ext}$
requires the complementary thermodynamic extremal-limit
construction employed in Ref.~\cite{LogesNoumiShiu2020}. The finite-distance condition
$z_{\rm lin}\geq1$ can therefore be recast as an upper bound on the total mass
correction; the right-hand side is fixed by the undeformed mass and normalized
charge-to-mass ratio at the chosen background point:
\begin{equation}
\delta M_{\rm tot}(\rho,\mu)
\leq
M_0(\rho)
\left[
1-\frac{1}{z_0(\rho)}
\right].
\label{eq:sec4_WGC_general}
\end{equation}
For the regular nonextremal benchmark
$a=1/2$, $r_+=2$, and $\rho=0.95$,
Table~\ref{tab:sec4_benchmark_response} lists the
operator-resolved local ADM responses together with the
undeformed background quantities. These values determine
the local linear response and the mass threshold entering
the finite-distance condition.

\begin{table}[H]
\centering
\caption{Operator-resolved local ADM-mass responses and background
quantities for the benchmark
$a=1/2$, $r_+=2$, and $\rho=0.95$.}
\label{tab:sec4_benchmark_response}

\renewcommand{\arraystretch}{1.15}
\begin{tabular}{@{}l r@{}}
\toprule
\multicolumn{2}{c}{\textit{Local ADM-mass responses}} \\
\midrule
$\delta M_1$                  & $-0.1195824$ \\
$\delta M_4$                  & $-0.8919389$ \\
$\delta M_7$                  & $-6.0721284$ \\
$\delta M_9$                  & $-0.0234260$ \\
$\delta M_{12}^{\rm eff}$     & $+0.3577239$ \\
\midrule
\multicolumn{2}{c}{\textit{Background quantities}} \\
\midrule
$M_0$                         & $1.57$ \\
$z_0$                         & $0.993304$ \\
$M_0\left(1-z_0^{-1}\right)$  & $-0.0105838$ \\
\bottomrule
\end{tabular}
\end{table}

Each retained operator supplies one mass response. The local mass shift is
linear in the reduced renormalized couplings; the operator-resolved values in
the benchmark table therefore combine into a single response through the
coefficient-weighted sum written below for the local sector:
\begin{equation}
\delta M_{\rm L}
=
\sum_{I\in\{1,4,7,9,12^{\rm eff}\}}
\widehat c_I\,\delta M_I .
\label{eq:sec4_local_compact}
\end{equation}

The nonlocal response enters the same mass inequality. Adding the prescribed
nonlocal contribution to the explicitly calculated local shift gives the
finite-distance classical-bound-crossing condition at the benchmark; the mass threshold remains fixed
by the undeformed background quantities in the table:
\begin{equation}
\delta M_{\rm L}
+
\delta M_{\rm NL}(0.95,\mu)
\leq
-0.0105838 .
\label{eq:sec4_WGC_complete}
\end{equation}

The restriction $\widehat c_1=\widehat c_4=\widehat c_9=0$ selects a
two-coefficient plane. Only the two displayed local coefficient directions then
remain in the mass response; the nonlocal contribution shifts the right-hand
side of the resulting linear condition without altering the coefficients of
those local directions:
\begin{equation}
6.0721284\,\widehat c_7
-
0.3577239\,\widehat c_{12}^{\rm eff}
\geq
0.0105838
+
\delta M_{\rm NL}(0.95,\mu).
\label{eq:sec4_WGC_plane}
\end{equation}

The scans shown below explore both signs of the reduced
Wilson coefficients and should be interpreted as
unrestricted EFT response maps. We do not impose
forward-limit positivity bounds in constructing these
figures. Such bounds rely on additional assumptions about
the ultraviolet completion and are naturally formulated
for particular combinations of scattering-amplitude
coefficients. Translating them into the reduced
fixed-horizon combinations
$\widehat c_7$ and $\widehat c_{12}^{\rm eff}$
requires a separate matching analysis. The displayed
regions therefore characterize the radial response of the
effective theory and not the subset selected by a specific
unitary and causal ultraviolet completion
\cite{HamadaNoumiShiu2019}.

The local response vector is unchanged. At a prescribed nonlocal mass shift, the
finite-distance classical-bound-crossing line moves by translation in the reduced local
coefficient plane; its normal remains the vector fixed by the local ADM
responses computed at the same background point.

We measure the magnitude of the total ADM correction relative to the undeformed
mass and retain analogous measures for its local and nonlocal parts; the three
fractional responses are defined by absolute values below. Superextremality and
perturbative control require separate diagnostics:
\begin{equation}
\epsilon_{\rm tot}
=
\frac{|\delta M_{\rm tot}|}{M_0},
\qquad
\epsilon_{\rm L}
=
\frac{|\delta M_{\rm L}|}{M_0},
\qquad
\epsilon_{\rm NL}
=
\frac{|\delta M_{\rm NL}|}{M_0}.
\label{eq:sec4_epsilons}
\end{equation}
Only $\epsilon_{\rm tot}$ and $z_{\rm lin}$ are RG invariant. The separate
measures $\epsilon_{\rm L}$ and $\epsilon_{\rm NL}$ determine the distinction
between $\mathcal R_3$ and $\mathcal R_4$ at the reference scale $\mu=\mu_0$
in the minimal-subtraction scheme; this subdivision is a fixed-scale diagnostic
rather than an RG-invariant classification.

Classification first tests the normalized charge-to-mass ratio and then the
magnitudes of the total, local, and nonlocal corrections; the regions below
distinguish subextremality, larger total shifts, and small totals with or
without larger components. Five regions are distinguished in this
classification:
\begin{equation}
\begin{aligned}
\mathcal R_0:&\quad
z_{\rm lin}<1,
\\
\mathcal R_1:&\quad
z_{\rm lin}\geq1,\quad
\epsilon_{\rm tot}>0.03,
\\
\mathcal R_2:&\quad
z_{\rm lin}\geq1,\quad
0.01<\epsilon_{\rm tot}\leq0.03,
\\
\mathcal R_3:&\quad
z_{\rm lin}\geq1,\quad
\epsilon_{\rm tot}\leq0.01,\quad
\max(\epsilon_{\rm L},\epsilon_{\rm NL})>0.01,
\\
\mathcal R_4:&\quad
z_{\rm lin}\geq1,\quad
\epsilon_{\rm tot}\leq0.01,\quad
\epsilon_{\rm L},\epsilon_{\rm NL}\leq0.01 .
\end{aligned}
\label{eq:sec4_region_definitions}
\end{equation}
The $1\%$ and $3\%$ contours diagnose the magnitude of the
perturbative mass response; they are adopted numerical
thresholds for the scan and do not define fundamental
boundaries of effective-field-theory validity at the
chosen background point.

The scans treat the prescribed nonlocal amplitude
$\delta M_{\rm NL}$ as an independent response parameter;
changing its magnitude displaces the
classical-bound-crossing and perturbative-control regions,
so the figures display the consequences of this input
rather than an independently computed nonlocal correction.

\begin{figure*}[t]
\centering

\begin{subfigure}[t]{0.48\textwidth}
\centering
\includegraphics[
width=\linewidth
]{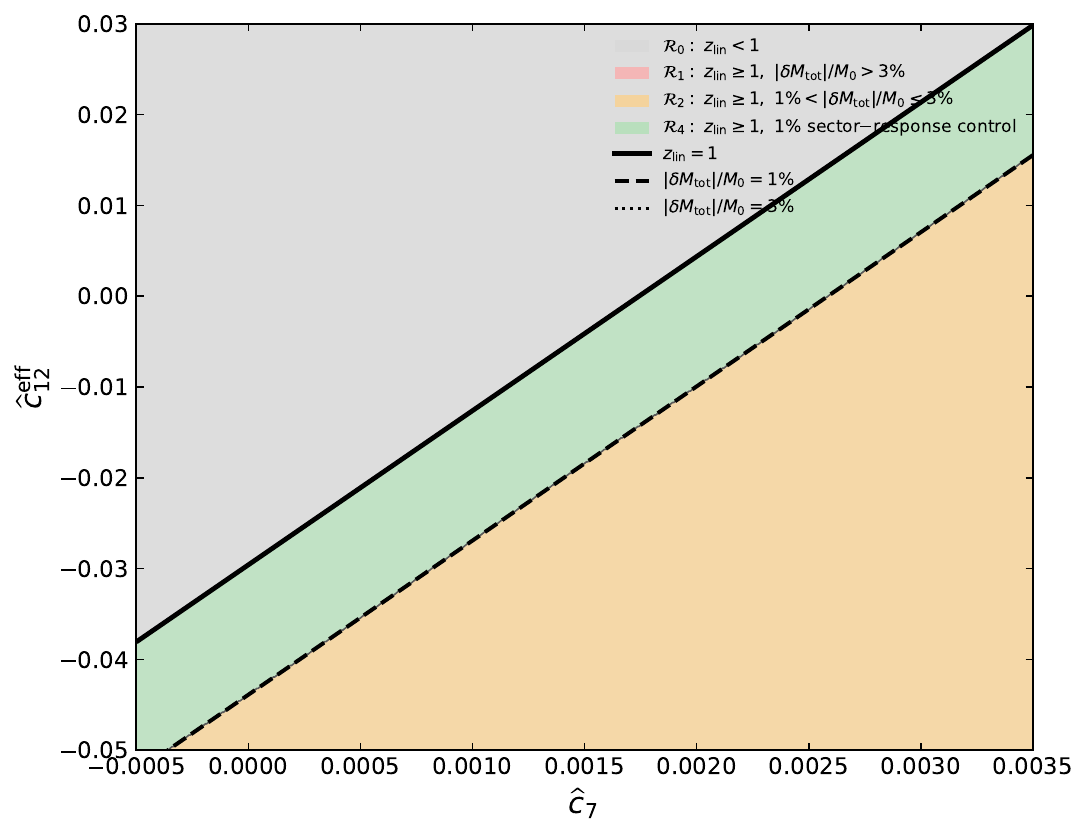}
\caption{
Local projection in the
$(\widehat c_7,\widehat c_{12}^{\rm eff})$ plane.
}
\label{fig:sec4_WGC_local_regions}
\end{subfigure}
\hfill
\begin{subfigure}[t]{0.48\textwidth}
\centering
\includegraphics[
width=\linewidth
]{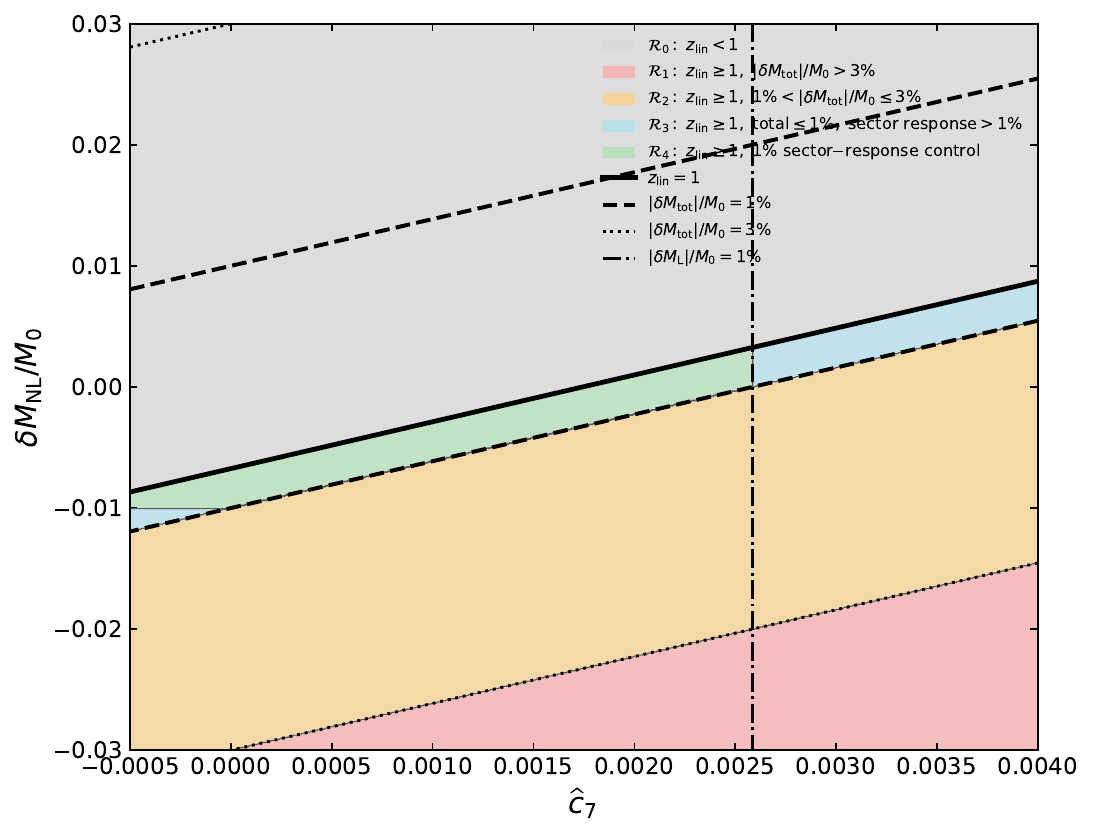}
\caption{
Combined scan in
$(\widehat c_7,\delta M_{\rm NL}/M_0)$
for $\widehat c_{12}^{\rm eff}=0$.
}
\label{fig:sec4_c7_NL_regions}
\end{subfigure}

\caption{
Finite-distance classical-bound-crossing and
EFT-control regions for $a=1/2$, $r_+=2$, and
$\rho=0.95$.
}
\label{fig:sec4_WGC_regions_I}
\end{figure*}

Local Wilson-coefficient dependence appears alone in
Fig.~\ref{fig:sec4_WGC_regions_I}(a). The region $\mathcal R_0$ occupies the
$z_{\rm lin}<1$ side of the solid boundary; crossing that line selects a mass shift that moves the
regular solution beyond the classical EMD charge-to-mass surface, and the restriction $\delta M_{\rm NL}=0$ gives
$\epsilon_{\rm tot}=\epsilon_{\rm L}$ throughout this local projection. The
cancellation region $\mathcal R_3$ is absent from this purely local projection;
the perturbatively controlled classical-crossing band is therefore identified directly with
$\mathcal R_4$, since the total response contains only the local mass correction.

The nonlocal response becomes an independent scan direction in
Fig.~\ref{fig:sec4_WGC_regions_I}(b). A negative $\delta M_{\rm NL}$ reduces the
ADM mass and moves the configuration toward the classical-crossing side; a positive
response increases the mass and displaces it toward the opposite side of the
same finite-distance boundary. Component cancellations now define a distinct
region. Within $\mathcal R_3$, the total mass correction remains below the
$1\%$ threshold although at least one component exceeds it; the cancellation
occurs in $\delta M_{\rm tot}$, which separates these points from the
sector-by-sector controlled region $\mathcal R_4$.

\begin{figure*}[t]
\centering

\begin{subfigure}[t]{0.48\textwidth}
\centering
\includegraphics[
width=\linewidth
]{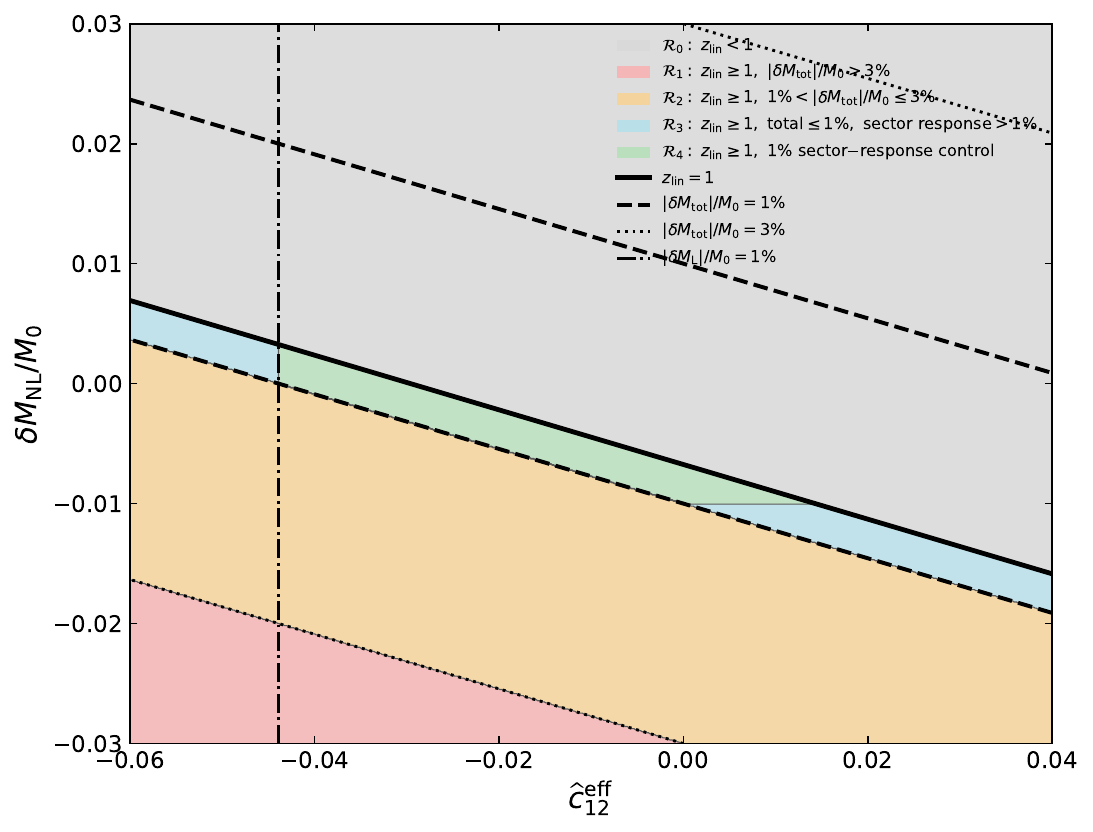}
\caption{
Combined scan in
$(\widehat c_{12}^{\rm eff},
\delta M_{\rm NL}/M_0)$
for $\widehat c_7=0$.
}
\label{fig:sec4_c12_NL_regions}
\end{subfigure}
\hfill
\begin{subfigure}[t]{0.48\textwidth}
\centering
\includegraphics[
width=\linewidth
]{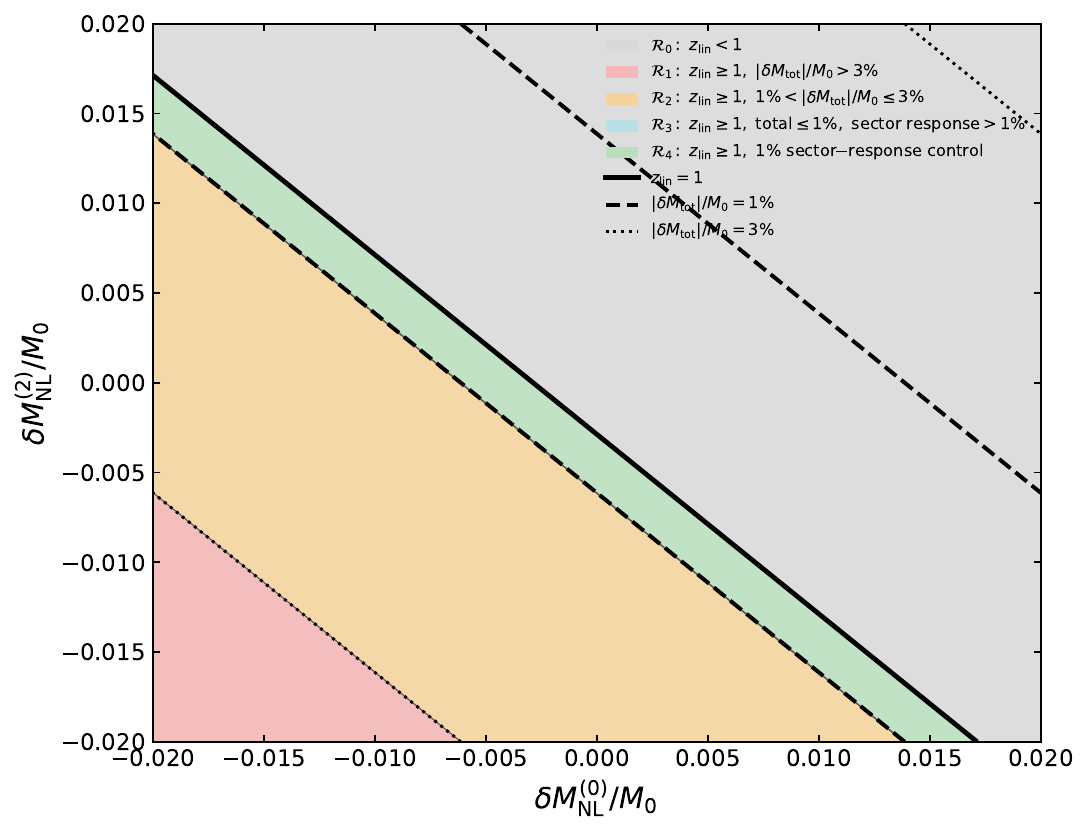}
\caption{
Scalar and rank-two nonlocal responses for
$\widehat c_7=10^{-3}$ and
$\widehat c_{12}^{\rm eff}=0$.
}
\label{fig:sec4_scalar_tensor_NL_regions}
\end{subfigure}

\caption{
Finite-distance classical-bound-crossing regions
including the local and prescribed nonlocal responses.
}
\label{fig:sec4_WGC_regions_II}
\end{figure*}

The complementary plane in Fig.~\ref{fig:sec4_WGC_regions_II}(a) reverses the sign
of the $\widehat c_{12}^{\rm eff}$ response relative to the dominant
$\widehat c_7$ direction; the coefficient $\delta M_{12}^{\rm eff}=+0.3577239$
in Table~\ref{tab:sec4_benchmark_response} fixes that sign at the benchmark.
Negative $\widehat c_{12}^{\rm eff}$ lowers the mass and moves the regular solution toward the classical-bound-crossing side.

The scalar and rank-two components enter additively in the total nonlocal mass
correction; separating their fractional responses exposes how each contribution
enters the finite-distance classical-bound-crossing condition without replacing their sum as
the relevant mass displacement. Scalar and rank-two responses remain separated:
\begin{equation}
\frac{\delta M_{\rm NL}}{M_0}
=
\frac{\delta M_{\rm NL}^{(0)}}{M_0}
+
\frac{\delta M_{\rm NL}^{(2)}}{M_0}
\label{eq:sec4_NL_fractional_split}
\end{equation}
Figure~\ref{fig:sec4_WGC_regions_II}(b) displays this decomposition through
approximately diagonal boundaries; their orientation follows from the
finite-distance classical-bound-crossing condition, which depends on the sum of the scalar and
rank-two logarithmic mass responses at the chosen background. The two sectors
remain dynamically distinct. Different partitions can therefore produce
identical extremality-ratio displacements whenever they yield the same
$\delta M_{\rm NL}$.

The mass reduction required to reach $z_{\rm lin}=1$ decreases along the regular
non-extremal branch as $\rho$ increases; the representative values below
quantify the relative decrease needed at three progressively smaller distances
from the classical extremality surface. Each entry compares with its undeformed
mass.
\begin{equation}
\begin{aligned}
\rho=0.80:\quad&
\frac{|\delta M|}{M_0}\simeq3.42\%,
\\
\rho=0.90:\quad&
\frac{|\delta M|}{M_0}\simeq1.46\%,
\\
\rho=0.95:\quad&
\frac{|\delta M|}{M_0}\simeq0.67\%.
\end{aligned}
\label{eq:sec4_required_mass_values}
\end{equation}
Perturbative control requires a separate assessment. The smaller required mass
decrease measures the reduced distance to the classical extremality surface
along the regular branch; it does not establish that the corresponding EFT
deformation remains perturbatively controlled, either in total or by sector.

For nonzero dilaton coupling, the endpoint $\rho\to1$ is singular even though it
is approached along regular non-extremal solutions; the horizon area and lapse
derivative exhibit the following scaling in that limit. The endpoint itself is
therefore excluded here:
\begin{equation}
\begin{aligned}
A_H
&=
4\pi r_+^2
(1-\rho)^{\frac{2a^2}{1+a^2}},
\\
\Delta'(r_+)
&=
\frac{1}{r_+}
(1-\rho)^{\frac{1-a^2}{1+a^2}}.
\end{aligned}
\label{eq:sec4_extremal_scaling}
\end{equation}
At finite distance, regular nonextremal backgrounds define the classical-bound-crossing regions above; the most controlled domain is $\mathcal R_4$,
where the configuration lies on the classical-bound-crossing side and the total, local, and combined
nonlocal ADM responses each remain below the adopted $1\%$ diagnostic level.

\section{Repulsive Force Conjecture and comparison with
the finite-distance charge-to-mass response}
\label{sec:rfc_wgc}

When massless scalar fields are present, superextremality and long-range
self-repulsion need not coincide; the dilaton in Einstein--Maxwell--dilaton
gravity adds an attractive contribution to the asymptotic interaction that
must enter the force balance
\cite{Palti2017,LustPalti2018,HeidenreichReeceRudelius2019,
Heidenreich2020,HarlowHeidenreichReeceRudelius2023}.
We cannot infer self-repulsion from charge-to-mass ratios alone. The
Repulsive Force Conjecture (RFC) complements the WGC through the complete
asymptotic force.

Extremality and force balance receive higher-derivative shifts through
generally different combinations of EFT Wilson coefficients; their comparison
must therefore track separate response directions even when the underlying
regular black-hole background is the same
\cite{CheungLiuRemmen2018,HamadaNoumiShiu2019,GoonPenco2020,
JonesMcPeak2020,LogesNoumiShiu2020,
CremoniniJonesLiuMcPeakTang2022,Aalsma2022}.
The regular finite-$\rho$ Gibbons--Maeda backgrounds are shared. The
fixed-charge radial solution supplies the ADM-mass responses; two diagnostics
monitor the scalar-charge response.

\subsection{RFC discriminant on the Gibbons--Maeda family}
\label{subsec:classical_rfc_wgc}

Gauge exchange between like charges is repulsive; the competing gravitational
and massless-scalar exchanges contribute attraction, so the leading self-force
depends on the balance of all three long-range interactions in the asymptotic
region
\cite{Palti2017,LustPalti2018,LeeLercheWeigand2019,
HeidenreichReeceRudelius2019,DudasGherghettaOliveVerner2024}.
We use the stated normalization for the discriminant:
\begin{equation}
F_{\rm long}(r)
=
\frac{\mathcal R}{r^2}
+\mathcal O(r^{-3}),
\qquad
\mathcal R
\equiv
Q^2-M^2-\Sigma^2,
\label{eq:rfc_discriminant_general}
\end{equation}
Dilaton charge is defined at spatial infinity. The expansion
$\phi=\phi_\infty+\Sigma/r+\mathcal O(r^{-2})$ defines the scalar charge;
$\mathcal R>0$ selects self-repulsion, $\mathcal R=0$ gives the no-force case,
and $\mathcal R<0$ corresponds to attraction in the normalization adopted for
the leading asymptotic black-hole self-force. The RFC constrains sufficiently
self-repulsive states in charge space at the spectrum level
\cite{HeidenreichReeceRudelius2019}; here, $\mathcal R$ supplies the
corresponding black-hole diagnostic.

The charge $\Sigma_0=-a r_-/(1+a^2)$ is fixed by the dilaton profile.
Substitution of this scalar charge into the background mass and electric-charge
relations determines the classical RFC discriminant; the result depends only
on the separation of the two radial parameters and takes the form
\begin{equation}
\mathcal R_0
=
-\frac14(r_+-r_-)^2
=
-\frac{r_+^2}{4}(1-\rho)^2.
\label{eq:R0_rho}
\end{equation}
Regular non-extremal members remain classically self-attractive; the family
approaches the no-force surface as $\rho\rightarrow1$ because the negative
discriminant tends to zero with the separation of the two horizon parameters
\cite{Heidenreich2020}. The RFC deficit is suppressed quadratically in
$1-\rho$. For nonzero dilaton coupling, the finite-distance deficit relative to the classical EMD surface is
linear. The Reissner--Nordstr\"om limit removes the scalar charge and
identifies the two classical surfaces; away from that limit, the
scalar-mediated attraction distinguishes the physical force criterion from the
charge-to-mass criterion
\cite{Heidenreich2020,LogesNoumiShiu2020,
LogesNoumiShiu2020Duality,CremoniniJonesLiuMcPeakTang2022}.



Specific Wilson-coefficient combinations govern the higher-derivative shifts
of extremality and long-range forces; the scalar charge and force discriminant
must therefore be expanded separately at first order to retain their distinct
dependence on the EFT couplings
\cite{CheungLiuRemmen2018,HamadaNoumiShiu2019,GoonPenco2020,
JonesMcPeak2020,CremoniniJonesLiuMcPeak2020,
LogesNoumiShiu2020,AalsmaColeLogesShiu2021,Aalsma2022}.
The charge-to-mass--RFC alignment diagnostic is formulated in the
reduced space of local renormalized Wilson coefficients
$\widehat c_I$, because it probes the relative orientation
of the operator-resolved response directions. The
logarithmic coefficients $b_i$ are fixed by the one-loop
effective theory and therefore do not define independent
scan directions in this coefficient space. At fixed
background and renormalization scale, their contribution
acts as an offset of the relevant saturation surface and
does not enter the normalized directional cosine defined
below.
We use the reduced static-electric basis in Eq.~\eqref{eq:sec4_local_basis}:
\begin{equation}
\begin{aligned}
\Sigma
&=
\Sigma_0+
\sum_I\widehat c_I\,\delta\Sigma_I,
\\
\mathcal R
&=
\mathcal R_0+
\sum_I\widehat c_I\,\delta\mathcal R_I,
\\
\delta\mathcal R_I
&=
-2M_0\delta M_I-2\Sigma_0\delta\Sigma_I.
\end{aligned}
\label{eq:rfc_first_order_response}
\end{equation}
Accordingly, the quantities $\delta\mathcal R_I$ defined
above characterize the operator-resolved RFC response in
the same reduced local coefficient space used for the
finite-distance charge-to-mass comparison.
Mass deformation is fixed by the validated radial solution. The scalar
response---which measures the change in dilaton-mediated
attraction---contributes to the force discriminant; a Wilson-coefficient direction that increases the
fixed-charge charge-to-mass response need not therefore produce the same RFC
displacement once this additional response is included
\cite{CremoniniJonesLiuMcPeakTang2022}.

The asymptotic expansion is taken operator by operator. The scalar
perturbation contains a modulus shift and a decaying charge term; its
large-radius expansion and boundary condition must retain the physical
scalar-charge response for each operator direction in the reduced basis:
\begin{equation}
\psi_I(r)
=
\delta\phi_{\infty,I}
+\frac{\delta\Sigma_I}{r}
+\mathcal O(r^{-2}),
\qquad
\psi_I+r\psi_I'\longrightarrow0,
\label{eq:rfc_scalar_asymptotics}
\end{equation}
The second asymptotic relation fixes the dilaton modulus without suppressing
the physical $1/r$ mode; the scalar-charge response is extracted instead from
the coefficient of that surviving tail at large radius. The direct-tail
estimator implements this extraction:
\begin{equation}
\delta\Sigma_I^{\rm tail}
=
\lim_{r\rightarrow\infty}r\,\psi_I(r).
\label{eq:deltaSigma_tail}
\end{equation}
The direct asymptotic tail is used as the primary extraction of
the scalar response. A second estimator is obtained from the
horizon potential and is retained as a complementary diagnostic
of the operator-resolved trends:
\begin{equation}
\delta\Sigma_I^{N}
=
-aQ\,\delta\Phi_{H,I}.
\label{eq:scalar_charge_noether}
\end{equation}
The superscript $N$ identifies the horizon/Noether estimator.
The two determinations are displayed separately and are not
combined into an averaged scalar response.
\subsection{Finite-distance charge-to-mass--RFC comparison}
\label{subsec:rfc_wgc_comparison}

In the ordered reduced basis
$I=\{1,4,7,9,12^{\rm eff}\}$, we define the response
vectors by
\begin{equation}
\begin{aligned}
\mathbf v_z
&=
\left(
-\delta M_1,\,
-\delta M_4,\,
-\delta M_7,\,
-\delta M_9,\,
-\delta M_{12^{\rm eff}}
\right),
\\
\mathbf v_{\rm RFC}^{X}
&=
\left(
\delta\mathcal R_1^{X},\,
\delta\mathcal R_4^{X},\,
\delta\mathcal R_7^{X},\,
\delta\mathcal R_9^{X},\,
\delta\mathcal R_{12^{\rm eff}}^{X}
\right),\\
&X\in\{\mathrm{tail},N\}.
\end{aligned}
\label{eq:wgc_rfc_response_vectors}
\end{equation}
An overall positive normalization of either response vector
does not affect the cosine defined below.

Reduced Wilson-coefficient space permits the comparison because
higher-derivative consistency conditions constrain linear combinations of EFT
couplings; the response directions must be evaluated in that common
coefficient space before their relative orientation is measured
\cite{CheungLiuRemmen2018,JonesMcPeak2020,GoonPenco2020,
CremoniniJonesLiuMcPeak2020,LogesNoumiShiu2020,
PhysRevD.110.044008}.
The fixed-charge charge-to-mass direction follows the negative ADM-mass response. Each RFC direction
follows its corresponding $\delta\mathcal R_I$ vector; the normalized inner
product below measures its orientation relative to the fixed-charge charge-to-mass direction for the
two separately propagated scalar-response diagnostics:
\begin{equation}
\cos\theta_{z,\rm RFC}^{X}
=
\frac{
\mathbf v_z\!\cdot\!\mathbf v_{\rm RFC}^{X}
}{
\lVert\mathbf v_z\rVert
\lVert\mathbf v_{\rm RFC}^{X}\rVert
},
\qquad
X\in\{\mathrm{tail},\mathrm N\}.
\label{eq:alignment_angle}
\end{equation}

\begin{table}[!t]
\centering
\caption{Finite-$\rho$ alignment between the fixed-charge
charge-to-mass response and the two RFC diagnostic
directions.}
\label{tab:rfc_wgc_alignment}
\small
\begin{tabular}{c cc cc}
\toprule
$\rho$
& $\cos\theta_{\rm tail}$
& $\theta_{\rm tail}$
& $\cos\theta_{\rm N}$
& $\theta_{\rm N}$
\\
\midrule
0.80 & 0.8787 & $28.51^\circ$ & 0.8849 & $27.76^\circ$ \\
0.90 & 0.9241 & $22.47^\circ$ & 0.9286 & $21.78^\circ$ \\
0.95 & 0.9658 & $15.02^\circ$ & 0.9668 & $14.80^\circ$ \\
\bottomrule
\end{tabular}
\end{table}

The two estimators are propagated separately. Across the finite-$\rho$ interval, their close numerical
agreement provides a useful comparison of the
operator-resolved scalar-response trends. The direct-tail
and horizon/Noether diagnostics are evaluated separately
on the same regular Gibbons--Maeda backgrounds.

\begin{figure}[!t]
\centering
\includegraphics[width=0.98\columnwidth]
{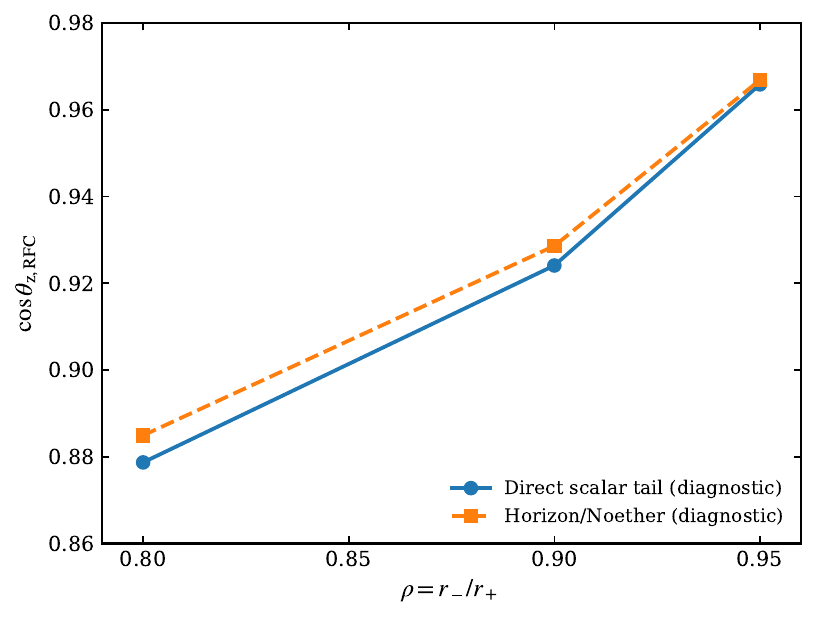}
\caption{Finite-$\rho$ alignment between the fixed-charge
charge-to-mass response and the direct-tail and
horizon/Noether RFC diagnostics.}
\label{fig:rfc_wgc_alignment}
\end{figure}

The data in Fig.~\ref{fig:rfc_wgc_alignment} match those in
Table~\ref{tab:rfc_wgc_alignment}. Near $\rho=0.95$, the two diagnostic curves
approach one another; the response directions inferred from the direct-tail
and horizon/Noether prescriptions each have $\cos\theta_{z,\rm RFC}>0.96$,
as shown by the plotted and tabulated alignment values.

At $a=1/2$, $r_+=2$, and $\rho=0.95$, the classical force discriminant leaves
a deficit of $-\mathcal R_0=2.5\times10^{-3}$; the coefficient-weighted
first-order response must compensate this deficit to reach the diagnostic
no-force surface at the chosen regular background. The responses from
Eq.~\eqref{eq:rfc_first_order_response} are tabulated in
Table~\ref{tab:rfc_response_rho095}.

\begin{table}[!t]
\centering
\caption{Operator-resolved RFC responses at $a=1/2$, $r_+=2$, and
$\rho=0.95$.  The two columns are separate scalar-charge diagnostics.}
\label{tab:rfc_response_rho095}
\renewcommand{\arraystretch}{1.15}
\begin{tabular}{@{}c rr@{}}
\toprule
$I$
& $\delta\mathcal R_I^{\rm tail}$
& $\delta\mathcal R_I^{\rm N}$ \\
\midrule
$1$            & $ 0.602438$ & $ 0.558869$ \\
$4$            & $-2.378752$ & $-2.287101$ \\
$7$            & $20.380283$ & $20.262264$ \\
$9$            & $ 0.121082$ & $ 0.119569$ \\
$12_{\rm eff}$ & $-1.573375$ & $-1.539849$ \\
\bottomrule
\end{tabular}
\end{table}

The coefficient-weighted response must reach $2.5\times10^{-3}$. In the plane
$(\widehat c_7,\widehat c_{12}^{\rm eff})$, two diagnostic saturation lines
are obtained from the direct-tail and horizon/Noether scalar-charge
prescriptions; each linear boundary compensates the same classical RFC deficit
at the benchmark and takes the form
\begin{equation}
\begin{aligned}
20.380283\,\widehat c_7
-1.573375\,\widehat c_{12}^{\rm eff}
&=2.5\times10^{-3},
\\
20.262264\,\widehat c_7
-1.539849\,\widehat c_{12}^{\rm eff}
&=2.5\times10^{-3}.
\end{aligned}
\label{eq:rfc_diagnostic_plane_095}
\end{equation}
The earlier classical-bound-crossing line is retained here. Eq.~\eqref{eq:sec4_WGC_plane}
gives the local saturation line once evaluated at $\delta M_{\rm NL}=0$;
the present comparison uses that same boundary in the reduced coefficient
plane and introduces no additional definition of the finite-distance classical-bound-crossing condition.

\begin{figure}[!t]
\centering
\includegraphics[width=0.98\columnwidth]
{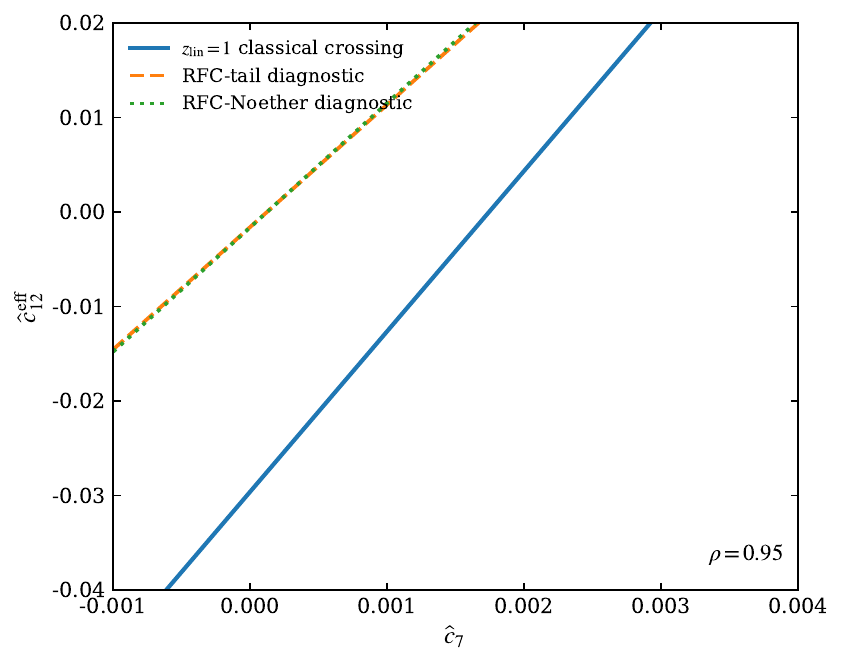}
\caption{Local classical-bound-crossing line and the two
RFC diagnostic lines in the
$(\widehat c_7,\widehat c_{12}^{\rm eff})$ plane at
$\rho=0.95$. The RFC curves are diagnostics rather than
model-independent exclusion boundaries.}
\label{fig:rfc_wgc_regions}
\end{figure}

We distinguish the two EFT response directions.
Figure~\ref{fig:rfc_wgc_regions} records their different orientations; the RFC
depends explicitly on the corrected dilaton charge in addition to the
ADM-mass deformation that sets the fixed-charge charge-to-mass response, as expected for
EFTs containing massless scalar interactions
\cite{CremoniniJonesLiuMcPeakTang2022}.

We restrict the comparison to one coefficient. The $\mathcal O_7$ direction
has the largest negative unit-coefficient ADM-mass response over the
finite-$\rho$ interval; restricting the scan to that direction reduces the
charge-to-mass--RFC comparison to the three thresholds listed in
Table~\ref{tab:c7_rfc_wgc_thresholds}.

\begin{table}[!t]
\centering
\caption{$z_{\rm lin}=1$ crossing threshold and RFC diagnostic thresholds along the
$\widehat c_7$ direction.}
\label{tab:c7_rfc_wgc_thresholds}
\small
\setlength{\tabcolsep}{3.2pt}
\begin{tabular}{@{}c ccc@{}}
\toprule
$\rho$
& $|\widehat c_7|_{z_{\rm lin}=1}$
& $|\widehat c_7|_{\rm RFC,tail}$
& $|\widehat c_7|_{\rm RFC,N}$
\\
\midrule
0.80
& $1.55636\times10^{-2}$
& $3.00544\times10^{-3}$
& $3.04794\times10^{-3}$
\\
0.90
& $4.66005\times10^{-3}$
& $5.56104\times10^{-4}$
& $5.61803\times10^{-4}$
\\
0.95
& $1.74301\times10^{-3}$
& $1.22668\times10^{-4}$
& $1.23382\times10^{-4}$
\\
\bottomrule
\end{tabular}
\end{table}

\begin{figure}[!t]
\centering
\includegraphics[width=0.98\columnwidth]
{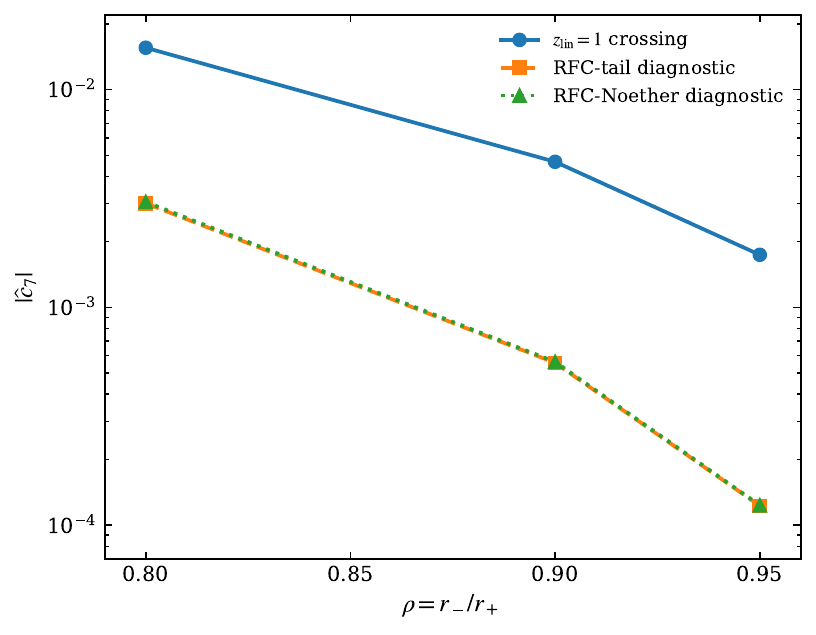}
\caption{Finite-$\rho$ $z_{\rm lin}=1$ crossing threshold and RFC diagnostic thresholds along
the $\widehat c_7$ direction.}
\label{fig:c7_rfc_wgc_thresholds}
\end{figure}

At $\rho=0.95$, the two RFC diagnostic thresholds are of order $10^{-4}$, and
the $z_{\rm lin}=1$ crossing threshold is of order $10^{-3}$; the diagnostic no-force condition is
consequently reached before crossing of the classical charge-to-mass surface along this
coefficient direction. All three thresholds are finite-distance diagnostics.
As $\rho=1$ is approached, all three thresholds decrease consistently with the
faster quadratic closing of the classical RFC deficit; their numerical values
still depend on the finite higher-derivative response coefficients.

The calculation remains confined to finite distance. For $a\neq0$, the
formal extremal electric endpoint is singular; the RFC curves therefore
characterize response directions in Wilson-coefficient space and cannot be
read as model-independent exclusion contours for the regular-background
calculation developed here. The charge-to-mass and RFC responses remain strongly
correlated, with one physical distinction: the latter includes the
dilaton-mediated long-range force in addition to the mass contribution that controls the fixed-charge
charge-to-mass displacement
\cite{HeidenreichReeceRudelius2019,Heidenreich2020,
CremoniniJonesLiuMcPeakTang2022,
HarlowHeidenreichReeceRudelius2023}.

\section{Conclusions and outlook}
\label{sec:conclusions}

We have obtained three main results for regular,
electrically charged Gibbons--Maeda backgrounds. First, in
the unit-weight minimal field-space-covariant
representative, the coupled graviton--photon--dilaton
operator yields the ultraviolet projection $A_i(a)$ on the
thirteen-element redundant EMD operator set and hence the
one-loop running of the local Wilson coefficients. The
result $A_6=0$ implies $\beta_6=0$ at this order, but does
not determine the finite matching coefficient of the
independent Weyl--Maxwell interaction.

Second, the corrected static-electric equations reduce to
a linear radial boundary-value problem at fixed physical
charge. For the benchmark $a=1/2$, $r_+=2$, and
$\rho=0.95$, the quartic electromagnetic direction gives
the largest negative unit-coefficient ADM-mass response,
$\delta M_7=-6.0721284$, whereas the effective
scalar--Maxwell direction gives
$\delta M_{12}^{\rm eff}=+0.3577239$. The nonlocal mass
response is retained as a prescribed contribution subject
to the renormalization-group consistency condition; its
finite value is not determined by the ultraviolet pole.

Third, the finite-distance charge-to-mass and RFC response
directions are strongly aligned but not identical. At
$\rho=0.95$, their directional cosines are $0.9658$ for
the direct-tail extraction and $0.9668$ for the
horizon/Noether diagnostic. Along the $\widehat c_7$
direction, the two RFC diagnostic thresholds are
approximately $1.23\times10^{-4}$, whereas the crossing
of the classical EMD charge-to-mass surface occurs at
$1.74301\times10^{-3}$. Thus, on this one-dimensional
coefficient slice, the diagnostic no-force surface is
reached before the classical-bound-crossing surface. The
difference originates from the dilaton-charge contribution
to the long-range force.

These results apply to regular configurations with
$\rho<1$ and to the explicitly specified
$c_6(\mu)=0$ matching slice. They characterize
finite-distance responses and do not constitute a
calculation of the higher-derivative correction to the
singular EMD extremality endpoint. The direct asymptotic
tail is used as the primary scalar-response extraction,
while the horizon/Noether construction provides a
complementary diagnostic.

Natural extensions include a thermodynamic determination
of the corrected extremality curve, evaluation of the
independent Weyl--Maxwell radial response, direct
calculation of the scalar and rank-two nonlocal form-factor
contributions, and ultraviolet matching of the finite
Wilson coefficients.

\section*{Acknowledgments}
The National Center for Scientific and Technical Research (CNRST) funds the work of S. Saoud and  M. A. Rbah under the PhD-Associate Scholarship Research (PASS). 


\appendix

\section{Technical details of the EMD one-loop calculation}
\label{app:vd_technical}

This appendix records only the technical ingredients that are not
displayed explicitly in Sec.~\ref{sec:quantum_effective_action}.
The general definitions of the minimal operator, the bundle
connection and curvature, the heat-kernel coefficient, the ultraviolet
vector $A_i(a)$, and the beta functions are those of
Eqs.~\eqref{eq:vd_minimal_operator}--\eqref{eq:vd_beta_general} and are
not repeated here. Bars on background quantities are suppressed, and
$(g)$, $(A)$, and $(\phi)$ label field-space sectors.

The calculation uses the unit-weight representative of
Eq.~\eqref{eq:vd_unit_gauge_weights} and the local Levi--Civita
connection of the field-space metric. It does not include the
nonlocal orbit-space part of the full Vilkovisky--DeWitt connection;
the result should therefore be understood in the scope stated in
Sec.~\ref{subsec:emd_vd_heat_kernel}.

The matter fluctuations are canonically normalized according to
\begin{equation}
\mathcal A_\mu=2\sqrt Z\,\mathfrak a_\mu,
\qquad
\Phi=2\varphi,
\qquad
Z=e^{-2a\phi},
\label{eq:app_canonical_matter_fields}
\end{equation}
while the graviton is a symmetric tensor with
$(\mathbb I_h)_{\mu\nu}{}^{\rho\sigma}
=\delta_{(\mu}^{\rho}\delta_{\nu)}^{\sigma}$.
For compactness, define the leading equations-of-motion carriers by
\begin{equation}
\begin{aligned}
\frac{\delta S_{\rm EMD}}{\delta g_{\mu\nu}}
&=-\sqrt{-g}\,\mathcal E_{(g)}^{\mu\nu},
&
\mathcal E_{(g)}
&=g_{\mu\nu}\mathcal E_{(g)}^{\mu\nu},
\\
\frac{\delta S_{\rm EMD}}{\delta A_\mu}
&=\sqrt{-g}\,\mathcal E_{(A)}^\mu,
&
\frac{\delta S_{\rm EMD}}{\delta\phi}
&=\sqrt{-g}\,\mathcal E_{(\phi)}.
\end{aligned}
\label{eq:app_eom_carriers}
\end{equation}
They vanish on solutions of the leading two-derivative EMD equations.

Writing the local connection contribution as
$C^{\rm LC}_{IJ}=-\Gamma^{K}_{\rm LC\,IJ}S_{{\rm EMD},K}$, the
metric--metric quadratic form is
\begin{equation}
\begin{aligned}
C^{\rm LC}_{(gg)}[h,h]
={}&\sqrt{-g}\Bigg[
-\mathcal E_{(g)\mu\nu}h^\mu{}_{\rho}h^{\nu\rho}
+\frac12\mathcal E_{(g)\mu\nu}h^{\mu\nu}h
\\
&
+\frac14\mathcal E_{(g)}h_{\mu\nu}h^{\mu\nu}
-\frac18\mathcal E_{(g)}h^2
\Bigg],
\end{aligned}
\label{eq:app_Cgg}
\end{equation}
and the remaining nonvanishing blocks are
\begin{equation}
\begin{aligned}
(C^{\rm LC}_{gA})^{\rho\sigma|\nu}
={}&\sqrt{-g}\Bigg[
-\frac14g^{\rho\sigma}\mathcal E_{(A)}^\nu
\\
&+\frac14\left(
g^{\sigma\nu}\mathcal E_{(A)}^\rho
+g^{\rho\nu}\mathcal E_{(A)}^\sigma
\right)\Bigg],
\\
(C^{\rm LC}_{g\phi})^{\rho\sigma}
={}&-\frac{\sqrt{-g}}4g^{\rho\sigma}\mathcal E_{(\phi)},
\\
(C^{\rm LC}_{AA})^{\mu\nu}
={}&\sqrt{-g}\left[
4Z\mathcal E_{(g)}^{\mu\nu}
-aZg^{\mu\nu}\mathcal E_{(\phi)}
\right],
\\
(C^{\rm LC}_{A\phi})^\mu
={}&a\sqrt{-g}\,\mathcal E_{(A)}^\mu,
\\
C^{\rm LC}_{\phi\phi}
={}&2\sqrt{-g}\,\mathcal E_{(g)}.
\end{aligned}
\label{eq:app_remaining_C_blocks}
\end{equation}
The transposed mixed blocks follow from Hessian symmetry. Mixed terms
are counted through
$\frac12\eta^IC^{\rm LC}_{IJ}\eta^J$, which fixes the factors of two.

In the symbolic extraction, the first- and zeroth-order matrices are
denoted by $\mathbb N_\mu$ and $\boldsymbol\Pi$. Their relation to the
notation of Eq.~\eqref{eq:vd_minimal_operator} is
\begin{equation}
\mathbb W_\mu=\frac12\mathbb N_\mu,
\qquad
\mathbb P=-\boldsymbol\Pi.
\label{eq:app_NW_PPi_dictionary}
\end{equation}
The nonvanishing bosonic first-derivative blocks are
\begin{equation}
\begin{aligned}
(W^{hA})^{ab|mn}
={}&-\sqrt Z\left(
F^{mn}g^{ab}+F^{bm}g^{an}+F^{am}g^{bn}
\right),
\\
(W^{Ah})^{a|mnp}
={}&-\frac{\sqrt Z}{2}\left(
F^{mp}g^{an}+F^{mn}g^{ap}
\right),
\\
(W^{A\phi})^{a|m}
={}&a\sqrt Z\,F^{am},
\\
(W^{\phi A})^{mn}
={}&a\sqrt Z\,F^{mn}.
\end{aligned}
\label{eq:app_W_blocks}
\end{equation}
All other first-derivative blocks vanish. The indices before the
vertical bar label the output component; the last index is the
derivative index. If the symbolic code uses
$\mathcal H=-(\mathcal D^2+\mathbb E_{\rm code})$, its endomorphism is
related to Eq.~\eqref{eq:vd_endomorphism} by
\begin{equation}
\mathbb E=-\mathbb E_{\rm code}.
\label{eq:app_endomorphism_sign_dictionary}
\end{equation}

With $X\equiv\nabla_\rho\phi\nabla^\rho\phi$, the nonvanishing matter
and scalar--tensor blocks of $\boldsymbol\Pi$ are
\begin{equation}
\begin{aligned}
\Pi^{h\phi}_{ab}
={}&-4aZF_a{}^\rho F_{b\rho}
+\frac14g_{ab}\mathcal E_{(\phi)}
+aZg_{ab}F^2
-4\nabla_a\nabla_b\phi,
\\
\Pi^{AA}_{am}
={}&\mathcal E_{(g)am}
-4ZF_a{}^\rho F_{m\rho}
-\frac a4g_{am}\mathcal E_{(\phi)}
-R_{am}
\\
&-2a\nabla_a\nabla_m\phi
+ag_{am}\Box\phi-a^2g_{am}X,
\\
\Pi^{A\phi}_{a}
={}&\frac{a}{4\sqrt Z}\mathcal E_{(A)a}
+2a\sqrt Z\,\nabla_\rho F_a{}^\rho
\\
&+4\sqrt Z\,F_a{}^\rho\nabla_\rho\phi
-4a^2\sqrt Z\,F_a{}^\rho\nabla_\rho\phi,
\\
\Pi^{\phi h}_{mn}
={}&-2aZF_m{}^\rho F_{n\rho}
-\frac18g_{mn}\mathcal E_{(\phi)}
+\frac a2Zg_{mn}F^2
\\
&-2\nabla_m\nabla_n\phi+g_{mn}\Box\phi,
\\
\Pi^{\phi A}_{m}
={}&\frac{a}{4\sqrt Z}\mathcal E_{(A)m}
+4\sqrt Z\,F_m{}^\rho\nabla_\rho\phi
\\
&-2a^2\sqrt Z\,F_m{}^\rho\nabla_\rho\phi,
\\
\Pi^{\phi\phi}
={}&\frac12\mathcal E_{(g)}-a^2ZF^2-4X.
\end{aligned}
\label{eq:app_Pi_matter_blocks}
\end{equation}
The graviton--photon blocks are
\begin{equation}
\begin{aligned}
\Pi^{hA}_{ab|m}
={}&\frac{1}{4\sqrt Z}
\left(
\mathcal E_{(A)b}g_{am}
+\mathcal E_{(A)a}g_{bm}
\right)
\\
&-2\sqrt Z
\left(\nabla_aF_{bm}+\nabla_bF_{am}\right)
\\
&+4a\sqrt Z
\left(F_{bm}\nabla_a\phi+F_{am}\nabla_b\phi\right)
\\
&+2a\sqrt Z\,g_{ab}F_m{}^\rho\nabla_\rho\phi
\\
&-2a\sqrt Z
\left(g_{am}F_b{}^\rho+g_{bm}F_a{}^\rho\right)
\nabla_\rho\phi,
\end{aligned}
\label{eq:app_Pi_hA}
\end{equation}
The transposed graviton--photon block is
\begin{equation}
\begin{aligned}
\Pi^{Ah}_{a|mn}
={}&\frac{1}{8\sqrt Z}
\left(
\mathcal E_{(A)n}g_{am}
+\mathcal E_{(A)m}g_{an}
-\mathcal E_{(A)a}g_{mn}
\right)
\\
&+\sqrt Z\Big(
\nabla_mF_{an}+\nabla_nF_{am}
-g_{mn}\nabla_\rho F_a{}^\rho
\\
&\hspace{16mm}
+g_{an}\nabla_\rho F_m{}^\rho
+g_{am}\nabla_\rho F_n{}^\rho
\Big)
\\
&-2a\sqrt Z
\left(F_{an}\nabla_m\phi+F_{am}\nabla_n\phi\right)
\\
&-2a\sqrt Z\Big(
g_{am}F_n{}^\rho+g_{an}F_m{}^\rho
-g_{mn}F_a{}^\rho
\Big)\nabla_\rho\phi.
\end{aligned}
\label{eq:app_Pi_Ah}
\end{equation}
For readability, the graviton block is decomposed as
\begin{equation}
\Pi^{hh}_{ab|mn}
=\Pi^{hh,F}_{ab|mn}
+\Pi^{hh,{\cal E}}_{ab|mn}
+\Pi^{hh,R}_{ab|mn}
+\Pi^{hh,\phi}_{ab|mn}.
\label{eq:app_Pi_hh_decomposition}
\end{equation}
Its four contributions are
\begin{equation}
\begin{aligned}
\Pi^{hh,F}_{ab|mn}
={}&-2Z\left(F_{an}F_{bm}+F_{am}F_{bn}\right)
\\
&+4Zg_{ab}F_m{}^\rho F_{n\rho}
+2Zg_{mn}F_a{}^\rho F_{b\rho}
\\
&
-2Z\Big(
g_{am}F_b{}^\rho F_{n\rho}
+g_{an}F_b{}^\rho F_{m\rho}
\\
&\hspace{13mm}
+g_{bm}F_a{}^\rho F_{n\rho}
+g_{bn}F_a{}^\rho F_{m\rho}
\Big)
\\
&+\frac12ZF^2
\Big(
g_{an}g_{bm}+g_{am}g_{bn}
\\
&\hspace{26mm}-2g_{ab}g_{mn}
\Big),
\end{aligned}
\label{eq:app_Pi_hh_F}
\end{equation}
\begin{equation}
\begin{aligned}
\Pi^{hh,{\cal E}}_{ab|mn}
={}&\frac12g_{ab}\mathcal E_{(g)mn}
+\frac12g_{mn}\mathcal E_{(g)ab}
\\
&-\frac12\Big(
g_{am}\mathcal E_{(g)bn}
+g_{an}\mathcal E_{(g)bm}
\\
&\hspace{13mm}
+g_{bm}\mathcal E_{(g)an}
+g_{bn}\mathcal E_{(g)am}
\Big)
\\
&+\frac14\mathcal E_{(g)}
\Big(
g_{an}g_{bm}+g_{am}g_{bn}
\\
&\hspace{26mm}-g_{ab}g_{mn}
\Big),
\end{aligned}
\label{eq:app_Pi_hh_EOM}
\end{equation}
\begin{equation}
\begin{aligned}
\Pi^{hh,R}_{ab|mn}
={}&-g_{mn}R_{ab}-g_{ab}R_{mn}
\\
&+\frac12\left(
g_{bn}R_{am}+g_{bm}R_{an}
+g_{an}R_{bm}+g_{am}R_{bn}
\right)
\\
&-\frac12\left(
g_{an}g_{bm}+g_{am}g_{bn}-g_{ab}g_{mn}
\right)R
\\
&+R_{ambn}+R_{anbm},
\end{aligned}
\label{eq:app_Pi_hh_R}
\end{equation}
\begin{equation}
\begin{aligned}
\Pi^{hh,\phi}_{ab|mn}
={}&2g_{mn}\nabla_a\phi\nabla_b\phi
+2g_{ab}\nabla_m\phi\nabla_n\phi
\\
&-2g_{bn}\nabla_a\phi\nabla_m\phi
-2g_{an}\nabla_b\phi\nabla_m\phi
\\
&-2g_{bm}\nabla_a\phi\nabla_n\phi
-2g_{am}\nabla_b\phi\nabla_n\phi
\\
&+\left(
g_{an}g_{bm}+g_{am}g_{bn}-g_{ab}g_{mn}
\right)X.
\end{aligned}
\label{eq:app_Pi_hh_phi}
\end{equation}
Together with Eq.~\eqref{eq:app_NW_PPi_dictionary}, these expressions
give all nonvanishing zeroth-order bosonic blocks.

For the complex ghost basis $(c^\mu,c)$, obtained by varying the gauge
functions in Eqs.~\eqref{eq:vd_ldw_diff_gauge} and
\eqref{eq:vd_u1_gauge}, the nonzero first-derivative maps in the same
$\mathbb N$ convention are
\begin{equation}
\begin{aligned}
(N_{\rm gh}^{\mu})^{a}{}_{U}
&=-4ZF^{a\mu},
&
(N_{\rm gh}^{\mu})^{U}{}_{b}
&=F_b{}^{\mu},
\\
(N_{\rm gh}^{\mu})^{U}{}_{U}
&=-2a\nabla^{\mu}\phi,
&
(N_{\rm gh}^{\mu})^{a}{}_{b}
&=0,
\end{aligned}
\label{eq:app_ghost_N_blocks}
\end{equation}
where $D$ and $U$ label the diffeomorphism and Abelian sectors.
The nonzero zeroth-order maps are
\begin{equation}
\begin{aligned}
(\Pi_{\rm gh})^{a}{}_{b}
={}&R^{a}{}_{b}
-4ZF^{a}{}_{\rho}F_{b}{}^{\rho}
-4\nabla^{a}\phi\nabla_{b}\phi,
\\
(\Pi_{\rm gh})^{U}{}_{b}
={}&\nabla_\rho F_b{}^\rho
-2aF_b{}^\rho\nabla_\rho\phi,
\end{aligned}
\label{eq:app_ghost_Pi_blocks}
\end{equation}
while $(\Pi_{\rm gh})^{a}{}_{U}$ and
$(\Pi_{\rm gh})^{U}{}_{U}$ vanish. The same conversion
$\mathbb W_{\rm gh}=\mathbb N_{\rm gh}/2$ and
$\mathbb P_{\rm gh}=-\boldsymbol\Pi_{\rm gh}$ is then used in the
heat-kernel formula of Eq.~\eqref{eq:vd_a4_general}.

\label{app:vd_reduction}
After covariant integrations by parts, Bianchi identities, and removal
of the explicitly separated equation-of-motion terms, the independent
derivative-free ledger before the last four-dimensional tensor
reduction is most compactly written by defining
\begin{equation}
\begin{aligned}
\mathcal T_R
&=R_{\mu\rho\nu\sigma}R^{\mu\nu\rho\sigma},
\\
\mathcal T_{RFF}
&=ZR_{\mu\rho\nu\sigma}F^{\mu\nu}F^{\rho\sigma},
\\
\mathcal T_{F^4}
&=Z^2F_\mu{}^\nu F_\nu{}^\rho
F_\rho{}^\sigma F_\sigma{}^\mu.
\end{aligned}
\label{eq:app_crossed_invariants}
\end{equation}
One obtains
\begin{equation}
\begin{aligned}
a_{4,\rm ind}^{\rm net}
={}&\frac{17}{36}\mathcal O_1
-\frac{73}{72}\mathcal O_2
+\frac{11}{36}\mathcal O_3
+\frac12\mathcal T_R
\\
&+\frac{2+a^2}{12}\mathcal O_4
+\frac{8+a^2}{6}\mathcal O_5
-2\mathcal O_6+4\mathcal T_{RFF}
\\
&-\frac{4(1+a^2)}{3}T_{F^4}
+\frac{1+a^2}{2}\mathcal O_7
-\frac{2}{3}\mathcal O_9
-\frac{1}{3}\mathcal O_{10}\\
&-\frac{1}{6}\mathcal O_{11}
+\frac{1}{3}\mathcal O_{12}
-\frac{2}{3}\mathcal O_{13}.
\end{aligned}
\label{eq:app_raw_projection_ledger}
\end{equation}
The required four-dimensional identities are
\begin{equation}
\mathcal T_R=\frac12\mathcal O_3,
\qquad
\mathcal T_{RFF}=\frac12\mathcal O_6,
\qquad
\mathcal T_{F^4}=\frac12\mathcal O_7+\frac14\mathcal O_8.
\label{eq:app_projection_identities}
\end{equation}
They imply directly
\begin{equation}
\begin{aligned}
    -2\mathcal O_6+4\mathcal T_{RFF}=0,
\qquad
-\frac{4(1+a^2)}{3}T_{F^4}
+\frac{1+a^2}{2}\mathcal O_7\\
=
-\frac{1+a^2}{6}\mathcal O_7
-\frac{1+a^2}{3}\mathcal O_8 .
\end{aligned}
\label{eq:app_projection_checks}
\end{equation}
which reproduces the two checks $A_6=0$ and
$A_8=2A_7$ quoted in Sec.~\ref{subsec:emd_one_loop_projection}. Substitution of
Eq.~\eqref{eq:app_projection_identities} into
Eq.~\eqref{eq:app_raw_projection_ledger} reproduces the complete vector
in Eq.~\eqref{eq:vd_A_coefficients}; the projection residual vanishes.
Because integrations by parts, equation-of-motion terms, the Euler
density, and perturbative field redefinitions relate different bases,
this statement applies to the operator convention adopted in the main
text.
No separate renormalization formulas or special-coupling tables are
included here: they follow immediately by substituting
Eq.~\eqref{eq:vd_A_coefficients} into Eq.~\eqref{eq:vd_beta_general}.
This avoids duplicating the results already stated in
Sec.~\ref{subsec:emd_one_loop_projection}.




\onecolumngrid
\section{Effective variational sources and fixed-charge radial reduction}
\label{app:local_sources}

All variations are performed before evaluation on the undeformed
Gibbons--Maeda background; only terms linear in the EFT coefficients
are retained.  Define
\begin{equation}
\mathcal L X
\equiv
\ln\!\left(\frac{-\Box_{(s)}}{\mu^2}\right)X,
\qquad
s=\operatorname{rank}(X).
\label{eq:app_compact_log_notation}
\end{equation}
Here $\Box_{(0)}$ and $\Box_{(2)}$ are respectively the scalar and
rank-two covariant d'Alembertians.
The symbols $X$ and $Y$ denote the two local covariant structures
connected by the form factor:
\begin{equation}
\operatorname{rank}(X)=\operatorname{rank}(Y)=s,
\qquad
X\boldsymbol\cdot\mathcal L_{(s)}Y
\ \text{is a scalar}.
\label{eq:app_XY_definition}
\end{equation}
Thus $X,Y$ are scalars for $s=0$ and rank-two tensors for $s=2$.
Examples are $(X,Y)=(R,R)$ or $(R,ZF^2)$ for $s=0$, and
$(X_{\mu\nu},Y^{\mu\nu})=(R_{\mu\nu},R^{\mu\nu})$ or
$(R_{\mu\nu},ZF^{\mu\rho}F^\nu{}_{\rho})$ for $s=2$.

\subsection{Complete electromagnetic source}
\label{app:complete_electromagnetic_source}

\paragraph{Definition.}
$J_{\rm EFT}^{\nu}$ is the higher-derivative contribution to the
Maxwell equation, $\nabla_\mu(ZF^{\mu\nu})=4\pi J_{\rm EFT}^{\nu}$:
{\footnotesize
\begin{equation}
\begin{aligned}
J_{\rm EFT}^{\nu}
=
\nabla_\mu
\Bigg\{
&
4\widehat c_4\,
ZR\,F^{\mu\nu}
+
8\widehat c_7\,
Z^2
\left(
F_{\alpha\beta}F^{\alpha\beta}
\right)
F^{\mu\nu}+
4\widehat c_{12}\,
Z
\left(
\nabla_\alpha\phi\nabla^\alpha\phi
\right)
F^{\mu\nu}+
4\widehat c_{13}\,
Z
\nabla^{[\mu}\phi\,
\nabla_\rho\phi\,
F^{|\rho|\nu]}
\\
&
+
4b_4\,
ZF^{\mu\nu}
\mathcal LR+
8b_7\,
ZF^{\mu\nu}
\mathcal L
\left(
ZF_{\alpha\beta}F^{\alpha\beta}+
4b_{12}\,
ZF^{\mu\nu}
\mathcal L
\left(
\nabla_\alpha\phi\nabla^\alpha\phi
\right)
\right)+
2b_5 Z
\Bigg[
\left[
\mathcal L
R^{\mu}{}_{\rho}
\right]
F^{\rho\nu}\\
&-
\left[
\mathcal L
R^{\nu}{}_{\rho}
\right]
F^{\rho\mu}
\Bigg]+
2b_{13}Z
\Bigg\{
\left[
\mathcal L
\left(
\nabla^\mu\phi\,\nabla_\rho\phi
\right)
\right]F^{\rho\nu}
-
\left[
\mathcal L
\left(
\nabla^\nu\phi\,\nabla_\rho\phi
\right)
\right]F^{\rho\mu}
\Bigg\}.
\end{aligned}
\label{eq:app_JEFT_complete}
\end{equation}
}

\begin{equation}
J_{\rm EFT}^{\nu}\big|_{\bar b_1,\bar b_2,b_9,b_{10},b_{11}}=0.
\label{eq:app_JEFT_zero_channels}
\end{equation}

\subsection{Complete dilaton source}
\label{app:complete_dilaton_source}

\paragraph{Definition.}
$\mathcal S_{\rm EFT}$ is the higher-derivative contribution to the
dilaton equation in the convention of
Eq.~\eqref{eq:sec4_effective_sources}:

\begin{equation}
\begin{aligned}
\mathcal S_{\rm EFT}
={}&
2a\widehat c_4\,
ZR\,F_{\rho\sigma}F^{\rho\sigma}
+
4a\widehat c_7\,
Z^2
\left(
F_{\rho\sigma}F^{\rho\sigma}
\right)^2+
4\widehat c_9\,
\nabla_\mu
\left[
\left(
\nabla_\rho\phi\nabla^\rho\phi
\right)
\nabla^\mu\phi
\right]+
2a\widehat c_{12}\,
Z
\left(
\nabla_\rho\phi\nabla^\rho\phi
\right)
F_{\alpha\beta}F^{\alpha\beta}
\\
&
+
2\widehat c_{12}\,
\nabla_\mu
\left[
ZF_{\rho\sigma}F^{\rho\sigma}
\nabla^\mu\phi
\right]+
2a\widehat c_{13}\,
Z
F^{\mu\rho}F^\nu{}_{\rho}
\nabla_\mu\phi\nabla_\nu\phi+
2\widehat c_{13}\,
\nabla_\mu
\left[
ZF^{\mu\rho}F^\nu{}_{\rho}
\nabla_\nu\phi
\right]+
2a b_4\,
ZF_{\rho\sigma}F^{\rho\sigma}
\mathcal LR
\\
&
+
4a b_7\,
ZF_{\rho\sigma}F^{\rho\sigma}
\mathcal L
\left(
ZF_{\alpha\beta}F^{\alpha\beta}
\right)+
4b_9\,
\nabla_\mu
\Bigg[
\nabla^\mu\phi\,
\mathcal L
\left(
\nabla_\rho\phi\nabla^\rho\phi
\right)
\Bigg]+
2b_{10}\,
\nabla_\mu
\Bigg[
\nabla^\mu\phi\,
\mathcal LR
\Bigg]
\\
&
+
2b_{12}\,
\nabla_\mu
\Bigg[
\nabla^\mu\phi\,
\mathcal L
\left(
ZF_{\rho\sigma}F^{\rho\sigma}
\right)
\Bigg]+
2a b_{12}\,
ZF_{\rho\sigma}F^{\rho\sigma}
\left[
\mathcal L
\left(
\nabla_\alpha\phi\nabla^\alpha\phi
\right)
\right]+
2a b_5\,
ZF^{\mu\rho}F^\nu{}_{\rho}
\left[
\mathcal L
R_{\mu\nu}
\right]
\\
&
+
2b_{11}\,
\nabla_\mu
\Bigg[
\left[
\mathcal L
R^{\mu\nu}
\right]
\nabla_\nu\phi
\Bigg] +
2b_{13}\,
\nabla_\mu
\Bigg[
\left[
\mathcal L
\left(
ZF^{\mu\rho}F^\nu{}_{\rho}
\right)
\right]
\nabla_\nu\phi
\Bigg] +2a b_{13}\,
ZF^{\mu\rho}F^\nu{}_{\rho}
\left[
\mathcal L
\left(
\nabla_\mu\phi\nabla_\nu\phi
\right)
\right].
\end{aligned}
\label{eq:app_SEFT_complete}
\end{equation}

\begin{equation}
\mathcal S_{\rm EFT}\big|_{\bar b_1,\bar b_2}=0.
\label{eq:app_SEFT_zero_channels}
\end{equation}

\subsection{Complete metric source}
\label{app:complete_metric_source}

\paragraph{Definition.}
$T_{\mu\nu}^{\rm EFT}$ is the higher-derivative contribution to the
Einstein equation.  For the metric dependence of the form factor, set
\begin{equation}
\mathcal K_{\mu\nu}[X,Y]
\equiv
-2X\mathbin{\boldsymbol\cdot}
\left[
\frac{\delta\mathcal L_{(s)}}{\delta g^{\mu\nu}}Y
\right],
\qquad s=\operatorname{rank}(Y),
\label{eq:app_metric_log_kernel}
\end{equation}
where $\boldsymbol\cdot$ denotes complete index contraction.  Then

\footnotesize
\begingroup
\allowdisplaybreaks[4]
\refstepcounter{equation}
\begin{align*}
T_{\mu\nu}^{\rm EFT}
={}&
\widehat c_1
\Big[
g_{\mu\nu}R^2
-4RR_{\mu\nu}
+4\nabla_\mu\nabla_\nu R
-4g_{\mu\nu}\Box R
\Big]+\widehat c_4
\Bigg[
-2Z F_{\rho\sigma}F^{\rho\sigma}G_{\mu\nu}
-2g_{\mu\nu}
\Box
\left(
ZF_{\rho\sigma}F^{\rho\sigma}
\right) +2\nabla_\mu\nabla_\nu
\left(
ZF_{\rho\sigma}F^{\rho\sigma}
\right)
\\
&
-4ZR F_{\mu\rho}F_\nu{}^\rho
\Bigg]+\widehat c_7
\Bigg[
g_{\mu\nu}Z^2
\left(
F_{\rho\sigma}F^{\rho\sigma}
\right)^2
-8Z^2
\left(
F_{\alpha\beta}F^{\alpha\beta}
\right)
F_{\mu\rho}F_\nu{}^\rho
\Bigg] +\widehat c_9
\Bigg[
g_{\mu\nu}
\left(
\nabla_\rho\phi\nabla^\rho\phi
\right)^2
-4
\left(
\nabla_\rho\phi\nabla^\rho\phi
\right)
\nabla_\mu\phi\nabla_\nu\phi
\Bigg]
\\
&
+\widehat c_{12}
\Bigg[
g_{\mu\nu}Z
\left(
\nabla_\rho\phi\nabla^\rho\phi
\right)
F_{\alpha\beta}F^{\alpha\beta} -2Z F_{\alpha\beta}F^{\alpha\beta}
\nabla_\mu\phi\nabla_\nu\phi
-4Z
\left(
\nabla_\alpha\phi\nabla^\alpha\phi
\right)
F_{\mu\rho}F_\nu{}^\rho
\Bigg]+\widehat c_{13}
\Bigg[
g_{\mu\nu}Z
\nabla_\alpha\phi\nabla_\beta\phi
F^{\alpha\rho}F^\beta{}_{\rho}
\\
&
-2Z
\left(
F_{\mu\rho}\nabla^\rho\phi
\right)
\left(
F_{\nu\sigma}\nabla^\sigma\phi
\right)-2Z
F^\rho{}_{\sigma}\nabla^\sigma\phi
\left(
F_{\rho\mu}\nabla_\nu\phi
+
F_{\rho\nu}\nabla_\mu\phi
\right)
\Bigg]+\bar b_1
\Bigg[
g_{\mu\nu}
R
\mathcal LR
-4R_{\mu\nu}
\mathcal LR+4\nabla_\mu\nabla_\nu
\left[
\mathcal LR
\right]
\\
&
-4g_{\mu\nu}\Box
\left[
\mathcal LR
\right]
\Bigg]+b_4
\Bigg[
-2G_{\mu\nu}
\mathcal L
\left(
ZF_{\rho\sigma}F^{\rho\sigma}
\right) -2g_{\mu\nu}\Box
\left[
\mathcal L
\left(
ZF_{\rho\sigma}F^{\rho\sigma}
\right)
\right]+2\nabla_\mu\nabla_\nu
\left[
\mathcal L
\left(
ZF_{\rho\sigma}F^{\rho\sigma}
\right)
\right]-4Z F_{\mu\rho}F_\nu{}^\rho
\left[
\mathcal LR
\right]
\Bigg] 
\\
&
+b_7
\Bigg[
g_{\mu\nu}
\left(
ZF_{\rho\sigma}F^{\rho\sigma}
\right)
\mathcal L
\left(
ZF_{\alpha\beta}F^{\alpha\beta}
\right)-8Z F_{\mu\rho}F_\nu{}^\rho
\mathcal L
\left(
ZF_{\alpha\beta}F^{\alpha\beta}
\right)
\Bigg] +b_9
\Bigg[
g_{\mu\nu}
\left(
\nabla_\rho\phi\nabla^\rho\phi
\right)
\mathcal L
\left(
\nabla_\alpha\phi\nabla^\alpha\phi
\right)
\\
&
-4\nabla_\mu\phi\nabla_\nu\phi
\mathcal L
\left(
\nabla_\alpha\phi\nabla^\alpha\phi
\right)
\Bigg]+b_{10}
\Bigg[
-2G_{\mu\nu}
\mathcal L
\left(
\nabla_\rho\phi\nabla^\rho\phi
\right) -2g_{\mu\nu}\Box
\left[
\mathcal L
\left(
\nabla_\rho\phi\nabla^\rho\phi
\right)
\right] +2\nabla_\mu\nabla_\nu
\left[
\mathcal L
\left(
\nabla_\rho\phi\nabla^\rho\phi
\right)
\right]
\\
&
-2\nabla_\mu\phi\nabla_\nu\phi
\left[
\mathcal LR
\right]
\Bigg] +b_{12}
\Bigg[
g_{\mu\nu}
\left(
\nabla_\rho\phi\nabla^\rho\phi
\right)
\mathcal L
\left(
ZF_{\alpha\beta}F^{\alpha\beta}
\right) -2\nabla_\mu\phi\nabla_\nu\phi
\mathcal L
\left(
ZF_{\alpha\beta}F^{\alpha\beta}
\right)-4Z F_{\mu\rho}F_\nu{}^\rho
\mathcal L
\left(
\nabla_\alpha\phi\nabla^\alpha\phi
\right)
\Bigg]
\\
&
+\bar b_2
\Bigg[
4R_{\rho(\mu}
\left[
\mathcal L
R_{\nu)}{}^\rho
\right] -4\nabla_\rho\nabla_{(\mu}
\left[
\mathcal L
R_{\nu)}{}^\rho
\right] +2\Box
\left[
\mathcal L
R_{\mu\nu}
\right]+2g_{\mu\nu}
\nabla_\rho\nabla_\sigma
\left[
\mathcal L
R^{\rho\sigma}
\right] -g_{\mu\nu}
R_{\rho\sigma}
\left[
\mathcal L
R^{\rho\sigma}
\right]
\Bigg] 
\\
&
+b_5
\Bigg[
g_{\mu\nu}
R_{\alpha\beta}
\mathcal L
\left(
ZF^{\alpha\rho}F^\beta{}_{\rho}
\right)-\Box
\left[
\mathcal L
\left(
ZF_{\mu\rho}F_\nu{}^\rho
\right)
\right]-g_{\mu\nu}
\nabla_\alpha\nabla_\beta
\left[
\mathcal L
\left(
ZF^{\alpha\rho}F^\beta{}_{\rho}
\right)
\right] +2\nabla_\alpha\nabla_{(\mu}
\left[
\mathcal L
\left(
ZF_{\nu)\rho}F^{\alpha\rho}
\right)
\right]
\\
&
-2Z F_{\mu\rho}F_{\nu\sigma}
\left[
\mathcal L
R^{\rho\sigma}
\right]-2Z F^\rho{}_{\sigma}
\Bigg(
F_{\rho\mu}
\left[
\mathcal L
R^\sigma{}_\nu
\right]
+
F_{\rho\nu}
\left[
\mathcal L
R^\sigma{}_\mu
\right]
\Bigg)
\Bigg]+b_{11}
\Bigg[
g_{\mu\nu}
R_{\alpha\beta}
\mathcal L
\left(
\nabla^\alpha\phi\nabla^\beta\phi
\right) -\Box
\left[
\mathcal L
\left(
\nabla_\mu\phi\nabla_\nu\phi
\right)
\right]
\\
&
-g_{\mu\nu}
\nabla_\alpha\nabla_\beta
\left[
\mathcal L
\left(
\nabla^\alpha\phi\nabla^\beta\phi
\right)
\right]+2\nabla_\alpha\nabla_{(\mu}
\left[
\mathcal L
\left(
\nabla_{\nu)}\phi\nabla^\alpha\phi
\right)
\right] -4
\left[
\mathcal L
R_{\rho(\mu}
\right]
\nabla_{\nu)}\phi\nabla^\rho\phi
\Bigg] +b_{13}
\Bigg[
g_{\mu\nu}
\nabla_\alpha\phi\nabla_\beta\phi
\mathcal L
\left(
ZF^{\alpha\rho}F^\beta{}_{\rho}
\right)
\\
&
-2Z F_{\mu\rho}F_{\nu\sigma}
\left[
\mathcal L
\left(
\nabla^\rho\phi\nabla^\sigma\phi
\right)
\right]-2Z F^\rho{}_{\sigma}
\Bigg[
F_{\rho\mu}
\left[
\mathcal L
\left(
\nabla^\sigma\phi\nabla_\nu\phi
\right)
\right]+
F_{\rho\nu}
\left[
\mathcal L
\left(
\nabla^\sigma\phi\nabla_\mu\phi
\right)
\right]
\Bigg]
\Bigg]+\bar b_1\mathcal K_{\mu\nu}[R,R]+b_4\mathcal K_{\mu\nu}[R,ZF^2]
\\
&
+b_7\mathcal K_{\mu\nu}[ZF^2,ZF^2]+b_9\mathcal K_{\mu\nu}[(\nabla\phi)^2,(\nabla\phi)^2]
+b_{10}\mathcal K_{\mu\nu}[R,(\nabla\phi)^2]
+b_{12}\mathcal K_{\mu\nu}[(\nabla\phi)^2,ZF^2]+\bar b_2\mathcal K_{\mu\nu}[R_{\alpha\beta},R^{\alpha\beta}]
\\
&
+b_5\mathcal K_{\mu\nu}
[R_{\alpha\beta},ZF^{\alpha\rho}F^\beta{}_{\rho}]+b_{11}\mathcal K_{\mu\nu}
[R_{\alpha\beta},\nabla^\alpha\phi\nabla^\beta\phi]
+b_{13}\mathcal K_{\mu\nu}
[\nabla_\alpha\phi\nabla_\beta\phi,
ZF^{\alpha\rho}F^\beta{}_{\rho}].
\tag{\theequation}\label{eq:app_TEFT_complete}
\end{align*}
\endgroup
\normalsize


\subsection{Variation of the logarithmic form factors}
\label{app:logarithmic_variation}

\begin{equation}
\mathcal L_{(s)}
\equiv
\ln\!\left(\frac{-\Box_{(s)}}{\mu^2}\right),
\label{eq:app_log_form_factor}
\end{equation}
\begin{equation}
\Gamma_{XY}
=
\int d^4x\,\sqrt{-g}\,
X\mathbin{\boldsymbol\cdot}\mathcal L_{(s)}Y,
\label{eq:app_generic_bilinear}
\end{equation}
\begin{equation}
\delta\Gamma_{XY}
=
\int d^4x\,
\delta\!\left(\sqrt{-g}\,X\boldsymbol\cdot\mathcal L_{(s)}Y\right),
\label{eq:app_generic_bilinear_variation}
\end{equation}
with
\begin{equation}
\delta\mathcal L_{(s)}
=
\int_0^\infty d\sigma\,
\frac{1}{-\Box_{(s)}+\sigma}
\,\delta(-\Box_{(s)})\,
\frac{1}{-\Box_{(s)}+\sigma}.
\label{eq:app_delta_log}
\end{equation}
For $s=0$,
\begin{equation}
\begin{aligned}
\delta(-\Box)f
={}&
-\delta g^{\alpha\beta}
\nabla_\alpha\nabla_\beta f
\\
&-
\left[
\nabla_\alpha\delta g^{\alpha\lambda}
-\frac12\nabla^\lambda
\!\left(g_{\alpha\beta}\delta g^{\alpha\beta}\right)
\right]\nabla_\lambda f .
\end{aligned}
\label{eq:app_delta_box_scalar}
\end{equation}
For $s=2$, $\delta\Box_{(2)}$ also contains the variation of the
rank-two bundle connection; Eq.~\eqref{eq:app_delta_box_scalar} is not
applied componentwise.

\subsection{Fixed-charge projection and active channels}
\label{app:fixed_charge_projection}

\paragraph{Conserved displacement.}
\begin{equation}
\nabla_\mu\mathfrak D^{\mu\nu}=0,
\qquad
\mathcal Q(r)
\equiv
\frac{1}{8\pi}
\int_{S_r^2}dS_{\mu\nu}\,\mathfrak D^{\mu\nu},
\qquad
\frac{d\mathcal Q}{dr}=0.
\label{eq:app_conserved_displacement}
\end{equation}
Here $\mathfrak D^{\mu\nu}$ is the antisymmetric integrand of
Eq.~\eqref{eq:sec4_Qphys_complete}; hence
$\mathcal Q(r)=Q_{\rm phys}$ and $\delta Q_{\rm phys}=0$ fixes the
electric perturbation.

\paragraph{Projected sources.}
\begin{equation}
\begin{aligned}
\mathbf B_I^{\rm L}(r)
&=
\left.\mathcal P\bigl[\mathcal X_I^{\rm L}\bigr]\right|_0,
\\
\mathbf B_{\rm NL}^{(s)}(r;\mu)
&=
\left.\mathcal P\bigl[\mathcal X_{\rm NL}^{(s)}\bigr]\right|_0,
\qquad s\in\{0,2\}.
\end{aligned}
\label{eq:app_projected_sources}
\end{equation}
\begin{equation}
\begin{aligned}
\mathcal X&\equiv(T_{\mu\nu},J^\mu,\mathcal S),
&\mathcal P:\mathcal X&\longmapsto\mathbf B,
\\
\left.\cdots\right|_0
&\equiv
\left.\cdots\right|_{\text{two-derivative background}}.
\end{aligned}
\label{eq:app_projection_definitions}
\end{equation}

\begin{center}
\centering
\refstepcounter{table}
\label{tab:app_active_channels}
\textbf{Table~\thetable.}
Active fixed-charge channels; barred coefficients are defined in
Eq.~\eqref{eq:sec4_bbar}.
\par\smallskip
\renewcommand{\arraystretch}{1.15}
\begin{tabular}{@{}lll@{}}
\toprule
Sector & Active coefficients & Reduction used in the radial problem \\
\midrule
Local
& $\widehat c_1,\widehat c_4,\widehat c_7,
   \widehat c_9,\widehat c_{12}^{\rm eff}$
& $\mathcal O_{13}=\tfrac12\mathcal O_{12}$ \\
Scalar nonlocal
& $\bar b_1,b_4,b_7,b_9,b_{10},b_{12}$
& scalar form factor $\mathcal L_{(0)}$ \\
Rank-two nonlocal
& $\bar b_2,b_5,b_{11},b_{13}$
& tensor form factor $\mathcal L_{(2)}$ \\
Absent on this background
& $b_6,b_8$
& $b_6=0$ and $F_{\mu\nu}\widetilde F^{\mu\nu}=0$ \\
\bottomrule
\end{tabular}
\end{center}
\begin{equation}
\begin{aligned}
\mathbf B_{\rm NL}^{(s)}&:\ \text{exact }\mathcal L_{(s)},
\\
\mathcal L_{(s)}&\not\longrightarrow\text{local expansion}.
\end{aligned}
\label{eq:app_nonlocal_prescription}
\end{equation}

\subsection{Reduced ultraviolet coefficients and RG check}
\label{app:reduced_renormalization}

\paragraph{Projection of the ultraviolet vector.}
\begin{equation}
\begin{aligned}
\widehat A_1
&=A_1
=\frac{17}{36},
\\
\widehat A_4
&=A_4
=\frac{2+a^2}{12},
\\
\widehat A_7
&=A_7+A_2+4A_3+\frac12A_5,
\\[-1mm]
&=\frac{41-2a^2}{24},
\\
\widehat A_9
&=A_9+4A_2+12A_3
+2A_{10}+2A_{11},
\\[-1mm]
&=\frac{17}{18},
\\
\widehat A_{12}^{\rm eff}
&=A_{12}+\frac12A_{13}+2A_2+8A_3
\\
&\quad+A_5+\frac12A_{11}
\\
&=\frac{22+a^2}{6}.
\end{aligned}
\label{eq:app_reduced_A}
\end{equation}
\paragraph{Running and scale check.}
\begin{equation}
\widehat\beta_I
\equiv
\mu\frac{d\widehat c_I}{d\mu}
=
-\frac{\widehat A_I(a)}{8\pi^2},
\qquad
I\in\{1,4,7,9,12^{\rm eff}\}.
\label{eq:app_reduced_beta_general}
\end{equation}
\begin{equation}
\mu\frac{d}{d\mu}
\left(
\Gamma_{\rm L}^{\rm rad}
+\Gamma_{\rm NL}^{\rm rad}
\right)
=0
+\mathcal O(\hbar^2),
\label{eq:app_radial_rg_cancellation}
\end{equation}
with the same projection applied to the local and nonlocal sectors.

\section{Radial boundary-value problem and scalar-response diagnostics}
\label{app:radial_reduction}
\small

\subsection{Affine system after the Maxwell constraint}
\label{app:radial_affine_system}

\paragraph{State vector after eliminating $\delta A_t'$ at
$\delta Q_{\rm phys}=0$.}
\begin{equation}
\mathbf Y(r)
=
\begin{pmatrix}
\delta(r) & \gamma(r) & \psi(r) & \psi'(r)
\end{pmatrix}^{\!T}.
\label{eq:app_radial_state}
\end{equation}
\begin{equation}
\mathbf Y'
=
\mathbb A(r)\mathbf Y
+\sum_I\widehat c_I\mathbf B_I^{\rm L}(r)
+\mathbf B_{\rm NL}^{(0)}(r;\mu)
+\mathbf B_{\rm NL}^{(2)}(r;\mu),
\label{eq:app_complete_radial_system}
\end{equation}
\begin{equation}
I\in\{1,4,7,9,12^{\rm eff}\},
\qquad Y_3'=Y_4.
\label{eq:app_radial_index_set}
\end{equation}
\begin{equation}
\mathbb A(r)
=
\begin{pmatrix}
A_{11}&A_{12}&A_{13}&A_{14}\\
A_{21}&A_{22}&A_{23}&A_{24}\\
0&0&0&1\\
A_{41}&A_{42}&A_{43}&A_{44}
\end{pmatrix}.
\label{eq:app_A_structure}
\end{equation}
%
\subsection{Regular horizon data and Frobenius compatibility}
\label{app:horizon_frobenius}

\paragraph{Near-horizon expansion.}
$x\equiv r-r_+$ and
\begin{equation}
\mathbb A
=
\frac{\mathbb R_H}{x}+\mathbb A_0+\mathcal O(x),
\qquad
\mathbf B
=
\frac{\mathbf b_H}{x}+\mathbf b_0+\mathcal O(x),
\label{eq:app_horizon_expansions}
\end{equation}
where $\mathbf B$ denotes one operator-resolved source.  The residue
matrix satisfies
\begin{equation}
\operatorname{spec}(\mathbb R_H)=\{-1,1,0,0\},
\qquad
\operatorname{rank}(\mathbb R_H)=2.
\label{eq:app_RH_spectrum}
\end{equation}
\begin{equation}
\lambda=-1:\ \text{singular mode},
\qquad
\dim\mathcal H_{\rm reg}=3.
\label{eq:app_regular_mode_count}
\end{equation}

\paragraph{Regular particular solution.}
\begin{equation}
\mathbf Y^{\rm part}
=
\mathbf y_0+x\mathbf y_1+\mathcal O(x^2),
\label{eq:app_particular_frobenius}
\end{equation}
Insertion into the radial system gives
\begin{equation}
\mathbb R_H\mathbf y_0=-\mathbf b_H,
\qquad
(\mathbb I-\mathbb R_H)\mathbf y_1
=\mathbb A_0\mathbf y_0+\mathbf b_0.
\label{eq:app_frobenius_equations}
\end{equation}
Define the Moore--Penrose pseudoinverse $M^+$ and
$\Pi_M^\perp\equiv\mathbb I-MM^+$.  Solvability requires
\begin{equation}
\Pi_{\mathbb R_H}^{\perp}\mathbf b_H=0,
\qquad
\Pi_{\mathbb I-\mathbb R_H}^{\perp}
\left(\mathbb A_0\mathbf y_0+\mathbf b_0\right)=0.
\label{eq:app_frobenius_compatibility}
\end{equation}
The coefficients are
\begin{equation}
\begin{aligned}
\mathbf y_0
&=-\mathbb R_H^+\mathbf b_H
+\mathbb N_0\boldsymbol\alpha,
\\
\operatorname{Im}\mathbb N_0
&=\ker\mathbb R_H,
\\
\mathbf y_1
&=(\mathbb I-\mathbb R_H)^+
\left(\mathbb A_0\mathbf y_0+\mathbf b_0\right)
+\mathbb N_1\boldsymbol\beta,
\\
\operatorname{Im}\mathbb N_1
&=\ker(\mathbb I-\mathbb R_H).
\end{aligned}
\label{eq:app_frobenius_general_coefficients}
\end{equation}
For the particular solution set
$\boldsymbol\alpha=\boldsymbol\beta=0$; the regular kernel is restored by
\begin{equation}
\mathbf Y(r)
=
\mathbf Y^{\rm part}(r)
+\sum_{k=1}^{3}C_k\mathbf H_k(r).
\label{eq:app_general_radial_solution}
\end{equation}
%
\subsection{Boundary conditions and asymptotic charges}
\label{app:radial_boundary_conditions}

\paragraph{Horizon and outer conditions.}
\begin{equation}
\delta(r_+)=0,
\qquad
\gamma(r_+)=0.
\label{eq:app_fixed_horizon}
\end{equation}
\begin{equation}
\delta(r_B)-\gamma(r_B)=0,
\qquad
\psi(r_B)+r_B\psi'(r_B)=0.
\label{eq:app_asymptotic_shooting_conditions}
\end{equation}
\begin{equation}
\psi=C_0+\frac{C_1}{r}+\mathcal O(r^{-2})
\quad\Longrightarrow\quad
\psi+r\psi'=C_0+\mathcal O(r^{-2}).
\label{eq:app_scalar_outer_condition_check}
\end{equation}

\paragraph{Numerical start.}
\begin{equation}
r_{\rm start}=r_++\epsilon_H,
\qquad
\epsilon_H=\eta\,(r_+-r_-),
\qquad
0<\eta\ll1,
\label{eq:app_horizon_start}
\end{equation}
with $\eta=10^{-3}$ in the production runs and varied in the
convergence test.

\paragraph{Asymptotic extraction.}
\begin{equation}
\delta(r)
=-\frac{2\,\delta M}{r}+\mathcal O(r^{-2}),
\qquad
\psi(r)
=\frac{\delta\Sigma}{r}+\mathcal O(r^{-2}).
\label{eq:app_asymptotic_responses}
\end{equation}
\begin{equation}
\begin{aligned}
-\frac{r}{2}\delta(r)
&=\delta M+\frac{m_1}{r}+\frac{m_2}{r^2},
\\
r\psi(r)
&=\delta\Sigma+\frac{s_1}{r}+\frac{s_2}{r^2}.
\end{aligned}
\label{eq:app_asymptotic_tail_fits}
\end{equation}
The acceptance test varies $r_B$, the fit window, $\eta$, and the
working precision.

\subsection{Shift-current identity and validation hierarchy}
\label{app:scalar_current_audit}

\paragraph{Symmetry and Noether quantity.}
\begin{equation}
\delta\phi=\varepsilon,
\qquad
\delta V=a\varepsilon V,
\label{eq:app_shift_transformation}
\end{equation}
where $V$ is the electrostatic potential and
$p_q\equiv\partial L_{\rm rad}/\partial q'$:
\begin{equation}
\mathcal J=p_\phi+aVp_V.
\label{eq:app_shift_current}
\end{equation}
\paragraph{Operator-resolved identity.}
\begin{equation}
\frac{d\mathcal J_I}{dr}
-\left(\mathcal E_{\phi,I}+aV_0\mathcal E_{V,I}\right)
=0.
\label{eq:app_noether_identity}
\end{equation}
\begin{equation}
\begin{aligned}
I&\in\{0,1,4,7,9,12,13\},
\\
\mathcal J_{13}&=\frac12\mathcal J_{12}
\qquad\text{(purely electric ansatz)}.
\end{aligned}
\label{eq:app_shift_verified_channels}
\end{equation}

\paragraph{Numerical residual.}
\begin{equation}
\varepsilon_{\mathcal J,I}
=
\frac{
\displaystyle
\max_{r\in\mathcal W}
\left|
\mathcal J_I'
-\mathcal E_{\phi,I}
-aV_0\mathcal E_{V,I}
\right|
}{
\displaystyle
\max_{r\in\mathcal W}
\left(
1,
|\mathcal J_I'|,
|\mathcal E_{\phi,I}+aV_0\mathcal E_{V,I}|
\right)
},
\label{eq:app_current_residual}
\end{equation}
Here $\mathcal W$ excludes both numerical endpoints. The residual $\epsilon_{J,I}$ defines the numerical consistency
test for the horizon/Noether estimator. In the present comparison,
this estimator is propagated only as the complementary diagnostic
specified in Sec.~\ref{sec:rfc_wgc}, whereas the direct asymptotic tail provides
the primary scalar-response extraction.

\bibliographystyle{unsrt}
\bibliography{Bib}

\end{document}